\documentclass[10pt,twocolumn,citeautoscript,floatfix,aps,prb,superscriptaddress]{revtex4-2}

\usepackage{amsmath}
\usepackage[T1]{fontenc}
\usepackage{mathtools}
\usepackage{physics}
\usepackage{appendix}

\usepackage{graphicx}
\graphicspath{{./images/}}

\usepackage{epstopdf}
\usepackage{natbib}
\usepackage{multirow}
\usepackage{array}
\usepackage[usenames,dvipsnames]{color}
\usepackage{dcolumn}% 
\usepackage{bm}%
\usepackage{amssymb} %
\usepackage{booktabs}  
\usepackage{siunitx}
\usepackage{amssymb}
\usepackage[normalem]{ulem}
\usepackage{mathrsfs}
\usepackage{siunitx}
\usepackage[caption=false]{subfig}

\definecolor{my_blue}{RGB}{60,200,230}

\usepackage{soul} 
\usepackage{changes}

\usepackage[colorlinks=true,linkcolor=blue,citecolor=blue,urlcolor=magenta]{hyperref}

\makeatletter
\let\Hy@footnote@currentHref\relax
\makeatother

\begin{document}
\title{Bulk chirality index from the first-moment sum rule of natural circular dichroism}
\author{Asier Zabalo}
\affiliation{Physique Théorique des Matériaux, Q-MAT, Université de Liège, B-4000 Sart-Tilman, Belgium}
\author{Fernando G\'omez-Ortiz}
\affiliation{Physique Théorique des Matériaux, Q-MAT, Université de Liège, B-4000 Sart-Tilman, Belgium}
\author{Eric Bousquet}
\affiliation{Physique Théorique des Matériaux, Q-MAT, Université de Liège, B-4000 Sart-Tilman, Belgium}

\date{\today}
\begin{abstract}
We present a bulk chirality index that is formally defined as the
pseudoscalar part of the
first-order-in-$\mathbf{q}$ contribution to the second cumulant of the
current density, where $\mathbf{q}$ is the wave vector. It is a
time-reversal-even ground-state property that changes sign under improper
symmetry operations and is related, through the fluctuation-dissipation theorem, to the frequency-weighted integral of the natural circular
dichroism. In periodic crystals and within the Kohn-Sham approximation,
it is expressed exclusively in terms of
ground-state wave functions and their momentum-space gradients, together with
those of the Hamiltonian, and contains both orbital and spin contributions. The
orbital part is a purely two-body object that vanishes in one-electron
systems. The spin part contains a one-body term, related to the electron
chirality $\langle \boldsymbol{\sigma}\cdot\mathbf{p}\rangle$ used elsewhere,
and a two-body term, both of which vanish in nonmagnetic systems unless spin-orbit
coupling is present. In the molecular limit, it reduces to 
the chirality index of Hansen and Caldwell, i.e.,
the correlation
between the total velocity and the total angular momentum of the system.
We have
implemented this chirality index within the Kohn-Sham approximation in a custom version of
the open-source \textsc{abinit} package and applied it to several molecules
and crystals, including 
 trigonal selenium, for which the spin contribution is opposite in sign
and about 1\% of the total.
\end{abstract}

\maketitle

\section{Introduction}

An object is chiral when it cannot be superimposed onto its mirror image by rotations and translations alone, 
i.e., the point group of the object (for crystals, the crystal class) contains only 
proper rotations~\cite{barron2004molecular}. 
Chirality is therefore the \textit{absence} of improper symmetry operations~\cite{RevModPhys.71.1745}.
Its importance is clear from its role in pharmaceutical drug development 
and in the origin of life, where the emergence of biological homochirality remains one 
of the major open questions to date.
In condensed matter physics, chirality is at the basis of a variety
of phenomena~\cite{Bousquet_2025}, including
chirality-induced spin selectivity (CISS)~\cite{doi:10.1126/science.283.5403.814},
chiral phonons~\cite{Juraschek2025,Ishito2023}, electrical magnetochiral anisotropy~\cite{PhysRevLett.87.236602},
Kramers-Weyl fermions~\cite{Chang2018},
and structural phase transitions from 
an achiral to a chiral phase~\cite{Hirotsu1975,Hirotsu1977}.

These achiral-to-chiral structural phase transitions have 
renewed interest in whether chirality can form a ferroic order analogous to ferroelectricity~\cite{Bousquet_2025,SPALDIN2026100581}. 
Symmetry alone
answers much of this 
question~\cite{gomez-ortiz2026}. 
Chirality can be the primary order 
parameter of a structural 
transition in the Landau sense~\cite{PhysRevB.29.2655,10.1021/jacs.1c00391} but, at linear order, 
a uniform static field can favor one handedness only when the resulting 
enantiomorphic domains differ in 
polarization, strain or magnetization~\cite{Landau2008,toledano1987landau,Wadhawan:a17058,PhysRev.133.A1350,Aizu1973121,Konak_1978}.
What symmetry cannot provide, however, is the 
counterpart of the polarization, i.e.,
a quantity that measures
chirality.

Several structural descriptors have been proposed to quantify chirality,
and some have since been adapted to periodic crystals~\cite{Fecher2022},
including 
the continuous chirality measure (CCM)~\cite{10.1021/ja00106a053}, the 
Hausdorff distance~\cite{10.1021/ja00041a016} 
and the recently proposed helicity~\cite{PhysRevB.110.174112} (inspired by that used in fluid dynamics).
However, they are based exclusively on the geometry of the structure and 
do not account for the electronic degrees of freedom.

From the electronic point of view, the electric toroidal monopole (ETM), commonly denoted by 
$\mathcal{G}_0$, 
has been recently proposed as the order parameter for chirality~\cite{Kishine2022}. 
Building on this idea, 
Inda \textit{et al.}~\cite{10.1063/5.0204254} and Oiwa and Kusunose~\cite{1zq8-pqh8}  
quantified chirality through 
the ETM evaluated as the expectation value of symmetry-adapted multipoles in a localized basis, while
M\"uller \textit{et al.}~\cite{muller2026multipoles}
evaluated a local (atom-centered) version of the ETM from the density matrix and applied it to the two enantiomorphs
of tellurium. 
In a complementary approach, Miki \textit{et al.}~\cite{PhysRevLett.134.226401} 
computed from first principles the electron chirality of Te and CoSi, that is, 
the helicity-like projection of the electron spin onto its momentum,
$\langle \boldsymbol{\sigma}\cdot \mathbf{p}\rangle$. 
This quantity is the nonrelativistic limit of the chirality of the Dirac field, 
whose density Hoshino \textit{et al.} identified as an electric toroidal 
multipole density~\cite{PhysRevLett.130.256801}.
These electronic measures, however, have limitations of their own, e.g., the lack of an exact link
to a measurable property, the dependence on arbitrary choices (such as the
projection onto local multipoles) and, for some of them, the fact that they vanish identically
unless spin-orbit coupling is included, even though chirality does not require it.

A further intrinsic difficulty, common to structural and electronic measures alike,
arises from the fact that any signed pseudoscalar measure of chirality
must vanish at some chiral configurations, commonly referred to as chiral zeros~\cite{doi:10.1139/v99-223}, complicating their interpretation even further. 
Taken together, these limitations call for a theory analogous
to the modern theory of polarization, i.e., 
 a bulk quantity defined in terms of ground-state wave functions 
that is able to quantify chirality and is linked to a measurable physical property~\cite{SPALDIN2026100581}.

For a long time, natural optical activity (NOA) has 
been the standard optical probe for chirality.
In fact, early research on 
optical activity suggested an apparent 
one-to-one correspondence between the two.
However, it soon became evident that optical activity does not necessarily require structural chirality.
The latter transforms as a time-reversal-even pseudoscalar~\cite{BARRON1986423}, 
whereas the (axial) gyration tensor that characterizes NOA also contains a polar vector and 
a rank-2 symmetric traceless pseudotensor~\cite{10.1063/1.433207}, both of which 
can be nonzero in some achiral point groups.
NOA therefore senses chirality but it is not a measure of it and, in addition, 
is not a ground-state property but an optical response function.

A possible solution to this problem was 
proposed long ago in the
molecular context by Hansen~\cite{Hansen1977HigherorderSR} and Caldwell~\cite{Caldwell01021977}.
Through the sum rules for the rotatory strengths that they derived independently, 
Hansen and Caldwell showed that the zeroth moment vanishes identically 
(Condon's sum rule), as do the second and fourth moments. The first and 
third moments, in contrast, reduce to well-defined ground-state expectation values.
Hansen proposed to use these nonvanishing moments as ``chirality indices'' 
of the ground-state wave function~\cite{Hansen1977HigherorderSR}. 
To the best of our knowledge, 
this idea has not been pursued since, and it has never been formulated for 
crystals with periodic boundary conditions.
In the context of solids, the zeroth moment of natural circular dichroism
has been derived recently by Pozo Ocaña and Souza in Ref.~\cite{SciPostPhys.14.5.118},
thus extending Condon's sum rule to crystals
(see also Ref.~\cite{PhysRevB.108.165119}).
To date, the first moment derived by Hansen and Caldwell for molecules, which is
the lowest nonvanishing moment with $k\geq 0$ and thus the lowest one carrying structural information,
remains unexplored in crystals.

In this work, we extend the first-moment sum rule for the rotatory strength derived by Hansen and Caldwell to
crystals with periodic boundary conditions, and propose the resulting ground-state quantity as a 
bulk chirality index in solids. 
We start from Hansen's expression, which is the
ground-state expectation value of the product between the total
velocity and the total angular momentum of the system.
We note that such a quantity is the molecular limit of the 
pseudoscalar (Levi-Civita-contracted) part of the 
first-order-in-$\mathbf{q}$
contribution to the second cumulant of the current density.
This observation enables a direct link with the localization tensor of
Souza, Wilkens and Martin~\cite{PhysRevB.62.1666}, which, in finite systems, is
the second cumulant of the position 
operator.
Even though the position
operator is ill-defined in solids with periodic boundary conditions, the localization tensor
enjoys a Bloch formulation in crystals and is expressed
exclusively in terms of $\partial_\mathbf{k}$ ($d/d\mathbf{k}$)
wave functions. Through the fluctuation-dissipation theorem, it is linked to
the $1/\omega$-weighted integral of the (absorptive symmetric) optical conductivity, where
$\omega$ is the frequency. Similarly, within the Kohn-Sham approximation our bulk chirality index
can be expressed in terms of ground-state and $\partial_\mathbf{k}$
wave functions only, and is related to the $\omega$-weighted integral
of the natural circular dichroism.
We extend the definition of the bulk chirality index to include
the spin magnetic moment, thus obtaining an object that contains
both orbital and spin contributions. The one-body part
of the spin contribution that we derive here is directly related to the
electron chirality of Refs.~\cite{PhysRevLett.130.256801,PhysRevLett.134.226401}. 
In addition, our formulation contains a
two-body spin term. Both spin contributions vanish in a
nonmagnetic system unless spin-orbit coupling (SOC) is present. The
orbital part, on the other hand, survives without SOC but vanishes
for one-electron systems. For practical calculations, we evaluate the bulk chirality index within 
the Kohn-Sham picture and consider only insulators.

The rest of the manuscript is organized as follows. 
In Sec.~\ref{sec_hansen} we first recall Hansen's chirality index for a finite
system, where only the orbital contribution to the angular momentum is considered. 
We write the original expression, first obtained independently by Hansen~\cite{Hansen1977HigherorderSR} 
and Caldwell~\cite{Caldwell01021977} in 1977, and recast it
within the Kohn-Sham picture in a form
where the position operator appears only through its off-diagonal (occupied-empty) block. 
This form is the one that can be immediately extended to periodic crystals, which we do in Sec.~\ref{sec_bloch}.
The spin magnetic moment is added in Sec.~\ref{sec_spin}. 
We give in Sec.~\ref{sec_sum} a formal definition of the chirality 
index as the pseudoscalar part of the first-order-in-$\mathbf{q}$
contribution to the second cumulant of the current density. 
Through the fluctuation-dissipation theorem, we derive a sum rule
relating the chirality index, a ground-state property of the crystal,
to the frequency-weighted integral of the natural circular dichroism (CD), 
a physically measurable optical response of the system.
This sum rule in molecules is implicit in
the literature~\cite{PhysRevB.13.5303,HansenBouman,Harris1977} and is 
anticipated, among others,  by the work of Hansen~\cite{Hansen1977HigherorderSR} and 
Caldwell~\cite{Caldwell01021977}.
The extension of this sum rule to crystals represents, to the best of our knowledge, one of the
achievements of this work.
In Sec.~\ref{sec_results} we present our numerical results for selected molecules and solids,
including the prototypical chiral crystal trigonal selenium. For this case, we compute the individual 
orbital and spin contributions to its chirality index, showing that the orbital part dominates while
the total spin contribution arises from a partial cancellation of two terms of
opposite sign.
We conclude the paper with a summary of our findings and an outlook in Sec.~\ref{sec_conclusions}.

\section{Theory}
\subsection{Hansen's and Caldwell's chirality index in molecules}\label{sec_hansen}
\subsubsection{Many-body expression}\label{sec_may_bod}
Consider a finite system of $N$ electrons with electronic eigenstates
described through the ground-state many-body wave function $\Psi_0$, with energy $E_0$ such that
the time-independent Schr\"odinger equation
$\hat{H}\ket*{\Psi_0}=E_0\ket*{\Psi_0}$ is fulfilled, where $\hat{H}$ is the Hamiltonian of the system. 
Excited states are labeled via $\Psi_l$ 
and obey an analogous time-independent  Schr\"odinger equation with $E_l$ eigenenergies. 

The rotatory strength of the transition $0\to l$, indicated with the symbol $R_l$, 
is given by~\cite{barron2004molecular}
\begin{equation}\label{eq_start}
R_l=\Im \bra*{\Psi_0}\boldsymbol{\mu}\ket*{\Psi_l}\cdot\bra*{\Psi_l}\mathbf{m}_L\ket*{\Psi_0}.
\end{equation}
Here, $\boldsymbol{\mu}$ and $\mathbf{m}_L$ are, respectively, the electric and magnetic dipole moments, given by
\begin{equation}
\begin{split}
\boldsymbol{\mu}&=-e\sum_{i=1}^N \mathbf{r}_i,\\
\mathbf{m}_L&=-\frac{e}{2}\mathbf{L}=-\frac{e}{2}\sum_{i=1}^N \mathbf{r}_i\times \mathbf{v}_i,
\end{split}
\end{equation}
where $\mathbf{r}_i$ and $\mathbf{v}_i$ are the position and velocity of
the $i$-th electron, $-e$ is the electron charge, and
$\mathbf{L}$ is the total orbital angular momentum per unit mass of the system (i.e., 
the angular momentum divided by $m_e$, where $m_e$ is the electron mass). The velocity
of each electron can be written as $\mathbf{v}_i=\frac{i}{\hbar}[H,\mathbf{r}_i]$.

The central object of our discussion is the 
$k$-th moment of the rotatory strengths, defined as~\cite{Hansen1977HigherorderSR,Caldwell01021977,barron2004molecular}
\begin{equation}\label{eq_Rk}
\mathcal{R}^{(k)}_L=\sum_{l\neq 0} (E_l-E_0)^k\,R_l.
\end{equation}
These moments were studied independently by Hansen~\cite{Hansen1977HigherorderSR} 
and Caldwell~\cite{Caldwell01021977}. Hansen proposed to use the nonvanishing moments 
as ``chirality indices'' of the ground-state wave function, while Caldwell referred to 
them as ``chirality operators''.
For $k=0$, Eq.~(\ref{eq_Rk}) reduces to Condon's sum rule~\cite{RevModPhys.9.432}, 
$\mathcal{R}_L^{(0)}=0$. More generally, for randomly oriented 
molecules~\footnote{The case of oriented molecules is covered by Hansen in 
Ref.~\cite{Hansen1977HigherorderSR} and will not be pursued here.}, 
Hansen and Caldwell showed that the even moments $\mathcal{R}_L^{(2)}$ and 
$\mathcal{R}_L^{(4)}$ vanish as well~\footnote{We note,
however, that the vanishing of $\mathcal{R}_L^{(2)}$ and $\mathcal{R}_L^{(4)}$ relies on
local one-electron potentials and on 
central electron-electron forces; see Eq. (15) of Ref.~\cite{Hansen1977HigherorderSR}. This need not hold
with nonlocal pseudopotentials.}, 
whereas $\mathcal{R}_L^{(1)}$, $\mathcal{R}_L^{(3)}$, $\mathcal{R}_L^{(5)}$, and $\mathcal{R}_L^{(6)}$ reduce to nonvanishing ground-state expectation values. Moreover, all moments with $0\leq k<5$ vanish for one-electron systems, 
meaning that $\mathcal{R}_L^{(1)}$ and $\mathcal{R}_L^{(3)}$ are two-body quantities.

The focus of the present work is 
$\mathcal{R}_L^{(1)}$, which is the first
nonvanishing moment with $k\geq 0$ and can be written as a ground-state expectation value.~\footnote{The third moment $\mathcal{R}_L^{(3)}$, which Hansen also proposed as a
chirality index~\cite{Hansen1977HigherorderSR}, is likewise a ground-state
expectation value. In contrast to $\mathcal{R}_L^{(1)}$, however, it involves
the forces acting on the electrons,
rather than only their positions and velocities.}
First, we note that $(E_l-E_0)\bra*{\Psi_0}\mathbf{R}\ket*{\Psi_l}=
i\hbar\bra*{\Psi_0}\mathbf{V}\ket*{\Psi_l}$, where $\mathbf{R}=\sum_i\mathbf{r}_i$ and 
$\mathbf{V}=\sum_i\mathbf{v}_i$. In addition, the
$l=0$ term can be added to the sum in Eq.~(\ref{eq_Rk}) 
because its weight, $E_l-E_0$, vanishes;
this allows us to use $\sum_l\ket*{\Psi_l}\bra*{\Psi_l}=1$, where the sum runs over all states.
It follows that
\begin{equation}\label{eq_R1}
\mathcal{R}^{(1)}_L=\frac{e^2\hbar}{2}G_L,
\end{equation}
with
\begin{equation}\label{eq_GL}
G_L\equiv \Re\bra*{\Psi_0}\mathbf{V}\cdot\mathbf{L}\ket*{\Psi_0}.    
\end{equation}
Both Hansen~\cite{Hansen1977HigherorderSR} and Caldwell~\cite{Caldwell01021977}
derived this result, and higher-order $k$ moments of Eq.~(\ref{eq_Rk}), independently.

The expression given by Eq.~(\ref{eq_GL}) can be interpreted as an orbital helicity. 
It is a pseudoscalar (i.e., odd under parity $\mathcal{P}$ operation), 
since $\mathbf{V}$ is a polar
vector and $\mathbf{L}$ an axial one, and it is even under time
reversal $\mathcal{T}$, since both are odd. It therefore complies with the
$\mathcal{T}$-even, $\mathcal{P}$-odd symmetries, necessary but not sufficient for a chirality descriptor. 
Although Hansen explicitly states that the odd moments 
in $k$ of Eq.~(\ref{eq_Rk}) are quantitative measures of chirality~\cite{Hansen1977HigherorderSR}, 
we prefer to be more cautious and refer to them as chirality indices, a term Hansen himself also uses.

Focusing on $\mathcal{R}^{(1)}_L$, its two-body character becomes evident upon 
expanding the 
$\mathbf{V}\cdot\mathbf{L}$ operator as
\begin{equation}\label{eq_vl}
\mathbf{V}\cdot\mathbf{L}=\sum_{i=1}^N \mathbf{v}_i\cdot\mathbf{l}_i
+\sum_{i\neq j}^N \mathbf{v}_i\cdot\mathbf{l}_j,
\end{equation}
where $\mathbf{l}_i=\mathbf{r}_i\times\mathbf{v}_i$.
The first term in Eq.~(\ref{eq_vl}) is a one-body operator and can be written, for each electron, as 
$O_1=\epsilon_{abc}v^ar^bv^c$, where
$\epsilon_{abc}$ is the Levi-Civita symbol, $x^a$ represents the Cartesian direction $a$ of the operator $x\in\{r,v\}$,
and summation on repeated indices is implicitly assumed from now on. Since the operator $O_1$ is 
anti-Hermitian, $O_1^\dagger=-O_1$, its expectation value is purely imaginary; therefore, 
it does not contribute to $G_L$ in Eq.~(\ref{eq_GL}). 
This is the origin of Hansen's
observation that $\mathcal{R}_L^{(1)}$ vanishes for one-electron systems~\cite{Hansen1977HigherorderSR}.

\subsubsection{Kohn-Sham picture}
In order to evaluate Eq.~(\ref{eq_GL}) in practice, we work within the Kohn-Sham (KS) picture 
and replace the many-body ground state $\Psi_0$ by a Slater determinant $\Phi$ constructed from KS orbitals $\ket*{m}$ with energies 
$\varepsilon_{m}$.
We start by defining the projectors onto the occupied (occ) and unoccupied (unocc) subspaces,
\begin{equation}\label{eq_pq}
P=\sum_{m\in\text{occ}}\ket*{m}\bra*{m},\qquad Q=1-P.
\end{equation}
Note that our analysis is restricted to insulators.
It is also useful to introduce the symbol $\Tr$, which denotes the trace over the single-particle Hilbert space.
For an arbitrary operator $O=\sum_i o_i$, we have
\begin{equation}
\Tr(Po)=\bra*{\Phi}O\ket*{\Phi}=\sum_{m\in\text{occ}}\bra*{m}o\ket*{m}.
\end{equation}
The expectation value of the product of two operators,  $\mathbf{X}=\sum_i\mathbf{x}_i$ and $\mathbf{Y}=\sum_i\mathbf{y}_i$, on the other hand, reads as~\cite{McWeeny1989}
\begin{equation}\label{eq_expand}
\begin{split}
\bra*{\Phi}\mathbf{X}\cdot\mathbf{Y}\ket*{\Phi}=&\Tr(Px^ay^a)+\Tr(Px^a)\Tr(Py^a)\\
&-\Tr(Px^aPy^a).
\end{split}
\end{equation}
With those definitions, and recalling that the real part of the one-body term of $\mathbf{V}\cdot\mathbf{L}$ 
vanishes (see Eq.~(\ref{eq_vl}) and its subsequent discussion), we obtain
\begin{equation}\label{eq_tilde_GL}
\begin{split}
\tilde{G}_L&=\Re\bra*{\Phi}\sum_{i\neq j}^{N}\mathbf{v}_i\cdot(\mathbf{r}_j\times\mathbf{v}_j)\ket*{\Phi}\\
&=\epsilon_{abc}\Re\left[\Tr(Pv^a)\Tr(Pr^bv^c)-\Tr(Pv^a P r^bv^c)\right],
\end{split}
\end{equation}
where the tilded symbol $\tilde{G}_L$ is used to distinguish the KS object from the exact many-body quantity from 
Eq.~(\ref{eq_GL}).
The first and second terms in the second line of Eq.~(\ref{eq_tilde_GL}) are commonly referred
to as the direct and exchange terms, respectively. Up to prefactors and notation, 
our Eq.~(\ref{eq_tilde_GL})
is equivalent to Eq.~(12) of Ref.~\cite{Caldwell01021977}.
The direct term contains a contribution of the type 
$\Tr(Pv^a)$, which trivially 
vanishes in molecules~\cite{Caldwell01021977}; its Brillouin Zone (BZ) integral in crystals
also vanishes, 
so $\tilde{G}_L$ reduces to the exchange term, given by the second contribution in the second line of Eq.~(\ref{eq_tilde_GL}).
After some algebra (see Appendix~\ref{app_gl}), we obtain
\begin{equation}\label{eq_tilde_gl}
\tilde{G}_L=-\epsilon_{abc}\Re\Tr(Pr^aQv^bPv^c).
\end{equation}

\subsection{Bloch formulation for crystals}\label{sec_bloch}
In this section we extend the formulation of $\tilde{G}_L$ given
by Eq.~(\ref{eq_tilde_gl}) to crystals with periodic boundary conditions.
For the time being, we assume a nonmagnetic insulator
(spin is included into the formalism in Sec.~\ref{sec_spin}). As usual, the Kohn-Sham wave functions
are expressed as
\begin{equation}
\ket*{\psi_{m\mathbf{k}}}=e^{i\mathbf{k\cdot r}}\ket*{u_{m\mathbf{k}}}.
\end{equation}
Here $\ket*{u_{m\mathbf{k}}}$ are the cell-periodic Bloch functions satisfying 
\begin{equation}
    H_\mathbf{k}\ket*{u_{m\mathbf{k}}}=\varepsilon_{m\mathbf{k}}\ket*{u_{m\mathbf{k}}},
\end{equation}
where $m$ is the band index, $\mathbf{k}$
the crystal momentum and $H_\mathbf{k}$ is the cell-periodic part of the KS Hamiltonian, 
$H_\mathbf{k}=e^{-i\mathbf{k\cdot r}}He^{i\mathbf{k\cdot r}}$.

The main obstacle for generalizing the expression given by Eq.~(\ref{eq_tilde_gl}) to crystals 
is
the position operator, as it is ill-defined in solids with periodic boundary conditions~\cite{PhysRevLett.80.1800}.
Its commutator with an arbitrary lattice-periodic operator 
$O_\mathbf{k}=e^{-i\mathbf{k\cdot r}}Oe^{i\mathbf{k\cdot r}}$ is, nevertheless, periodic and satisfies
\begin{equation}\label{eq_comm}
[r^a, O_\mathbf{k}] = i\partial_{a} O_\mathbf{k},   
\end{equation}
where $\partial_a\equiv \partial_{k_a}$ represents a derivative 
in momentum space. For the case in which this periodic operator is the Hamiltonian, 
Eq.~(\ref{eq_comm}) yields 
the velocity operator, 
\begin{equation}
v^a=\frac{i}{\hbar}[H_\mathbf{k},r^a]=\frac{1}{\hbar}\partial_a H_\mathbf{k}.
\end{equation}

Instead, for $O=P$ or $O=Q$, where $P$ and $Q$ are, respectively,
the projectors onto the valence ($\mathcal{V}$) and conduction ($\mathcal{C}$) 
manifolds, see Eq.~(\ref{eq_pq}), we need to distinguish two different cases. 
The first case covers both the $P\mathbf{r}P$ and the $Q\mathbf{r}Q$ blocks, which are ill-defined in crystals
because a translation $\mathbf{r}\to \mathbf{r}+\mathbf{R}$, where $\mathbf{R}$ is a crystal lattice vector, sends
$P\mathbf{r}P \to P\mathbf{r}P+\mathbf{R}P$ and $Q\mathbf{r}Q \to Q\mathbf{r}Q+\mathbf{R}Q$. In contrast, both the $P\mathbf{r}Q$ and the $Q\mathbf{r}P$ blocks
are well defined because a similar translation sends 
$P\mathbf{r}Q \to P\mathbf{r}Q$ and  $Q\mathbf{r}P \to Q\mathbf{r}P$, 
where we have used the fact that $PQ=QP=0$.
We note that the off-diagonal blocks 
can be written as
\begin{equation}
P r^a Q = -P[r^a,P], \qquad Q r^a P = [r^a,P]P .
\end{equation}
Since $P$ is lattice periodic, Eq.~(\ref{eq_comm}) gives
$[r^a,P_\mathbf{k}] = i\partial_a P_{\mathbf k}$, and therefore 
\begin{equation}
\begin{split}
P r^a Q &\to -iP_{\mathbf k}(\partial_aP_{\mathbf k})Q_{\mathbf k},\\
Q r^a P &\to iQ_{\mathbf k}(\partial_aP_{\mathbf k})P_{\mathbf k}.
\end{split}
\end{equation}
The diagonal blocks, by contrast, cannot be obtained in this way, since
$P[r^a,P]P = Q[r^a,P]Q = 0$.

The derivative in momentum space of the projector onto the valence-band manifold
is given by
\begin{equation}\label{eq_pa}
\partial_aP_\mathbf{k}=\sum_{m\in\mathcal{V}}\left(
\ket*{\partial_a u_{m\mathbf{k}}}\bra*{u_{m\mathbf{k}}}+
\ket*{u_{m\mathbf{k}}}\bra*{\partial_a u_{m\mathbf{k}}}
\right),
\end{equation}
where
\begin{equation}
    \ket*{\partial_a u_{m\mathbf{k}}}\equiv Q_\mathbf{k}\ket*{\partial_{k_a}u_{m\mathbf{k}}}.
\end{equation}
These are commonly referred to as the $d/d\mathbf{k}$ wave functions, which
are orthogonal to the ground-state wave functions and 
satisfy  
\begin{equation}
    (H_\mathbf{k}-\varepsilon_{m\mathbf{k}})\ket*{\partial_au_{m\mathbf{k}}}=
    -Q_\mathbf{k}(\partial_aH_\mathbf{k})\ket*{u_{m\mathbf{k}}}.
\end{equation}

Note that Eq.~(\ref{eq_tilde_gl}) is written exclusively in terms of the $P\mathbf{r}Q$-type blocks,
meaning that its extension to periodic solids entails no difficulties.
Applying the rules above,
\begin{equation}\label{eq_gl_tr}
\tilde{g}_L=-\frac{s}{\hbar^2}\epsilon_{abc}\int_\mathbf{k}\Im\Tr\left[
P_\mathbf{k}(\partial_a P_\mathbf{k})
Q_\mathbf{k}(\partial_b H_\mathbf{k})P_\mathbf{k}(\partial_c H_\mathbf{k})
\right],
\end{equation}
where we have used the shorthand notation $\int_\mathbf{k}\equiv\int_\text{BZ}d^3k/(2\pi)^3$ for the 
Brillouin Zone (BZ) integration,
$s=2$ is the spin multiplicity 
and $\tilde{g}_L=\tilde{G}_L/\Omega$,
where $\Omega$ is the volume of the unit cell. 
Note that Eq.~(\ref{eq_gl_tr}) is manifestly a gauge-invariant bulk property, since it is
expressed as a trace involving only the ground-state projectors $P_\mathbf{k}$
and $Q_\mathbf{k}=1-P_\mathbf{k}$, and the Hamiltonian $H_\mathbf{k}$.
Upon substitution of Eq.~(\ref{eq_pa}) into Eq.~(\ref{eq_gl_tr}), we immediately obtain
\begin{equation}
\begin{split}
\tilde{g}_L = -\frac{s}{\hbar^2}\epsilon_{abc}\int_\mathbf{k}\Im
\sum_{m,n\in\mathcal{V}}
&\bra*{\partial_a u_{m\mathbf{k}}}
\partial_b H_\mathbf{k}
\ket*{u_{n\mathbf{k}}} \\
&\quad\times
\bra*{u_{n\mathbf{k}}}
\partial_c H_\mathbf{k}
\ket*{u_{m\mathbf{k}}}.
\end{split}
\end{equation} 

While the position operator is ill-defined in crystals with periodic boundary conditions, 
we have seen that the 
relevant distinction is not whether $\mathbf{r}$ appears, but which of its
blocks does; i.e., $Q\mathbf{r}Q$ and $P\mathbf{r}P$ or 
$Q\mathbf{r}P$ and $P\mathbf{r}Q$ \cite{RevModPhys.63.91}. 
A close precedent is the localization tensor of Souza, Wilkens and
Martin~\cite{PhysRevB.62.1666,PhysRevB.56.12847}, which is 
likewise a ground-state property where
the mapping
$Pr^aQ \to -iP_{\mathbf k}(\partial_aP_{\mathbf k})Q_\mathbf{k}$ yields a
well-defined gauge-invariant bulk property. 
In fact, there exists a formal parallel between the two (see Appendix~\ref{app_loc}).
Both
quantities obey a spectral sum rule that follows from the
fluctuation-dissipation theorem. While the localization tensor is given by the
$1/\omega$-weighted frequency integral of the absorptive part of the optical
conductivity~\cite{PhysRevB.62.1666}, 
we show in Sec.~\ref{sec_sum} that our bulk chirality index
is related to the $\omega$-weighted
integral of the circular dichroism.
Before doing so, however, we will include the spin contribution 
to Eq.~(\ref{eq_gl_tr}) in the next section.
\subsection{Including spins}\label{sec_spin}
So far we have considered only the orbital magnetic
moment. The total (spin and orbital) magnetic moment, in our many-body notation from 
Sec.~\ref{sec_may_bod}, is given by
\begin{equation}\label{eq_m_total}
    \mathbf{m}=-\frac{e}{2}\boldsymbol{\mathcal{L}},\qquad
    \boldsymbol{\mathcal{L}}=\mathbf{L}+\frac{g_s}{m_e}\mathbf{S},
\end{equation}
where $g_s\simeq 2.0023$ is the electron spin $g$ factor and
$\mathbf{S}=\frac{\hbar}{2}\sum_i \boldsymbol{\sigma}_i$. Here $\boldsymbol{\sigma}=(\sigma^x,\sigma^y,\sigma^z)$ is the Pauli vector, where $\sigma^a$ are the Pauli matrices, $a\in\{x,y,z\}$.
Once spins are included, the 
$k=1$ moment $\mathcal{R}^{(1)}$ is given by
\begin{equation}\label{eq_go_gL_gs}
\mathcal{R}^{(1)}=\frac{e^2\hbar}{2}G_0,\qquad G_0
=\Re\bra*{\Psi_0}\mathbf{V}\cdot\boldsymbol{\mathcal{L}}\ket*{\Psi_0},
\end{equation}
where we have defined
\begin{equation}\label{eq_gtotal}
G_0=G_L+G_\sigma,\qquad G_\sigma=\frac{g_s}{m_e}
\Re\bra*{\Psi_0}\mathbf{V}\cdot\mathbf{S}\ket*{\Psi_0}.
\end{equation}

In analogy to Eq.~(\ref{eq_vl}), we write
\begin{equation}\label{eq_VSigma}
\mathbf{V}\cdot\mathbf{S}=\frac{\hbar}{2}\left[\sum_{i=1}^N\mathbf{v}_i\cdot\boldsymbol{\sigma}_i
+\sum_{i\neq j}\mathbf{v}_i\cdot\boldsymbol{\sigma}_j\right].
\end{equation}
The spin term differs from the orbital one in an
important way since,
unlike $\mathbf v_i\cdot\mathbf l_i$, the one-body term
$\mathbf v_i\cdot\boldsymbol\sigma_i$ does not drop out of $G_\sigma$.
Crucially, we note that this one-body spin contribution is linked to 
$\langle\sum_i\mathbf p_i\cdot\boldsymbol\sigma_i\rangle$~\footnote{With nonlocal
pseudopotentials,
such a statement holds only approximately.},
where $\mathbf{p}$ is the momentum operator. It follows that the one-body part of $G_\sigma$ is, up to a constant factor, the electron chirality that Miki \textit{et al.} computed in Ref.~\cite{PhysRevLett.134.226401}.
Note that $G_\sigma$ contains, in addition,
a two-body part given by the second term on the right-hand side of Eq.~(\ref{eq_VSigma}).
In nonmagnetic insulators without spin-orbit coupling (SOC), both the one-body and the two-body contributions vanish because $[H,\mathbf{S}]=0$ and, therefore,
$G_\sigma=0$.

Within the Kohn-Sham approximation, see Eq.~(\ref{eq_expand}), we find that 
\begin{equation}\label{eq_gs}
\tilde{g}_\sigma=
\frac{g_s}{2m_e}\int_\mathbf{k}\Re\Tr \left[
P_\mathbf{k}(\partial_a H_\mathbf{k})Q_\mathbf{k}\sigma^a
\right],
\end{equation}
where $\tilde{g}_\sigma=\tilde{G}_\sigma/\Omega$ and the trace now also runs over spinor indices,
since it should be implicitly assumed that the bras and kets represent two-component spinor wave functions, while
the operators are described by $2\times 2$ matrices~\cite{PhysRevB.99.184404}.
In terms of summations over the occupied states only, we can write Eq.~(\ref{eq_gs}) as
\begin{equation}\label{eq_g_spin}
\begin{split}
\tilde{g}_\sigma=\frac{g_s}{2m_e}&\int_\mathbf{k}\Re\Bigg[
\sum_{m\in\mathcal{V}}
\bra*{u_{m\mathbf{k}}}(\partial_aH_\mathbf{k})\sigma^a\ket*{u_{m\mathbf{k}}}\\
&-\sum_{m,n\in\mathcal{V}}\bra*{u_{m\mathbf{k}}}\partial_aH_\mathbf{k}\ket*{u_{n\mathbf{k}}}
\bra*{u_{n\mathbf{k}}}\sigma^a\ket*{u_{m\mathbf{k}}}
\Bigg].
\end{split}
\end{equation}

Finally, we remark that the total bulk chirality index $\tilde{g}_0$
is given by the sum of 
the orbital
and spin contributions, given, respectively, by Eqs.~(\ref{eq_gl_tr}) and (\ref{eq_gs}); i.e., 
$\tilde{g}_0=\tilde{g}_L+\tilde{g}_\sigma$. More explicitly,
\begin{equation}\label{eq_g0}
\begin{split}
\tilde{g}_0=&\frac{1}{\hbar^2}\epsilon_{abc}\int_\mathbf{k}
\Re\Tr\left[ P_\mathbf{k}(i\partial_aP_\mathbf{k})Q_\mathbf{k}(\partial_bH_\mathbf{k})P_\mathbf{k}(\partial_cH_\mathbf{k}) \right]\\
&+\frac{g_s}{2m_e}\int_\mathbf{k}\Re\Tr\left[
P_\mathbf{k}(\partial_aH_\mathbf{k})Q_\mathbf{k}\sigma^a
\right].
\end{split}
\end{equation}
Since the trace also runs over spinor indices, 
the explicit factor $s=2$ in
front of the orbital term in Eq.~(\ref{eq_gl_tr}) no longer appears.
\section{Sum rules}\label{sec_sum}
In this section we derive the sum rule connecting our bulk chirality index to the $\omega$-weighted
integral of natural circular dichroism. 
We will first derive an exact sum rule, valid for molecules and crystals, from the 
fluctuation-dissipation 
theorem~\cite{R_Kubo_1966,PhysRev.88.1382,PhysRev.83.34}. This sum rule provides a formal 
definition of the chirality index as the pseudoscalar part of the first-order-in-$\mathbf{q}$ contribution to the second cumulant of 
the current density. We then take the molecular limit and recover Hansen's expression for the 
chirality index in finite systems, as well as sum rules at arbitrary $k$. Finally, we evaluate 
the $k=1$ sum rule in crystals explicitly within the independent-particle Kohn-Sham picture.

Consider
the following expansion of the optical conductivity
tensor $\sigma_{ab}(\mathbf q,\omega)$ in powers of the wave vector $\mathbf q$,
\begin{equation}\label{eq_spatial}
    \sigma_{ab}(\mathbf q,\omega)\simeq \sigma_{ab}(\omega)+iq_c\,\sigma_{abc}(\omega),
\end{equation}
where $\sigma_{ab}(\omega)=\sigma_{ab}(\mathbf q=0,\omega)$ and
\begin{equation}\label{eq_sigma_deriv}
    \sigma_{abc}(\omega)=-i\,\frac{\partial\sigma_{ab}(\mathbf q,\omega)}{\partial q_c}\Big|_{\mathbf q=0},
\end{equation}
which describes first-order spatial dispersion of the optical
conductivity~\cite{agranovich1984crystal}. The $\mathcal T$-even and
$\mathcal T$-odd 
parts of $\sigma_{abc}(\omega)$ are given, respectively, by its
antisymmetric (A) and symmetric (S) components under $a\leftrightarrow b$ exchange,
\begin{equation}
    \sigma_{abc}(\omega)=\sigma^\text{A}_{abc}(\omega)+\sigma^\text{S}_{abc}(\omega),
\end{equation}
where $\sigma^\text{A}_{abc}=\frac{1}{2}(\sigma_{abc}-\sigma_{bac})$ and 
$\sigma^\text{S}_{abc}=\frac{1}{2}(\sigma_{abc}+\sigma_{bac})$.

The Hermitian (absorptive) part of the conductivity is given by
$\sigma^\text{H}_{ab}=\frac{1}{2}(\sigma_{ab}+\sigma_{ba}^*)$, while the anti-Hermitian
(reactive) part reads as $\sigma^\text{AH}_{ab}=\frac{1}{2}(\sigma_{ab}-\sigma_{ba}^*)$.
With our convention (see Eq.~(\ref{eq_spatial})
and the imaginary factor in the wave vector expansion), the real and imaginary parts of $\sigma^\text{A}_{abc}(\omega)$ describe,
respectively, natural circular dichroism and natural optical rotation, while
the imaginary and real parts of $\sigma^\text{S}_{abc}(\omega)$ describe,
respectively, nonreciprocal directional dichroism and nonreciprocal
birefringence~\cite{barron2004molecular,PhysRevB.82.245118,SciPostPhys.14.5.118}. 
The real and imaginary parts of $\sigma_{abc}(\omega)$ are related through the 
Kramers-Kronig relations~\cite{PhysRev.104.1760}
\begin{equation}\label{eq_kk}
\begin{split}
\Re\sigma_{abc}(\omega)&=\frac{2}{\pi}\,\mathcal{P}\int_{0}^{\infty}
\frac{\omega'\Im\sigma_{abc}(\omega')}{\omega'^2-\omega^2}\,d\omega',\\
\Im\sigma_{abc}(\omega)&=-\frac{2\omega}{\pi}\,\mathcal{P}\int_{0}^{\infty}
\frac{\Re\sigma_{abc}(\omega')}{\omega'^2-\omega^2}d\omega',
\end{split}
\end{equation}
where the symbol $\mathcal{P}$ represents the principal value.
\subsection{Exact sum rule from the fluctuation-dissipation theorem}\label{sec_exact}
Let $\mathbf{j(r)}$ be the current density operator, including the magnetization current 
coming from the spin magnetic moments, and let
\begin{equation}\label{eq_current}
     \mathbf{J}(\mathbf{q})=\int e^{-i \mathbf{q\cdot r}}\,\mathbf{j(r)}\,d^3r
\end{equation}
be its Fourier component so that $\mathbf{J(-q)}=\mathbf{J(q)}^\dagger$. With this convention, a monochromatic 
vector potential $\mathbf{A}(\mathbf{r})=\mathbf{A}(\mathbf{q})e^{i\mathbf{q\cdot r}}$ couples to the electrons
through $-\mathbf{J}(-\mathbf{q})\cdot\mathbf{A}(\mathbf{q})$. That is,
$J^b(-\mathbf{q})=-H_\mathbf{q}^{A_b}$, where $H^{A_b}_\mathbf{q}=\partial H/\partial A_b$
is the first-order Hamiltonian~\cite{PhysRevB.98.075153}.

For $\omega>0$, the Hermitian (absorptive) part of the optical conductivity is given,
in terms of the exact eigenstates of the system, by the Kubo formula~\cite{doi:10.1143/JPSJ.12.570}
\begin{equation}\label{eq_Kubo_exact}
\begin{split}
\sigma^\text{H}_{ab}(\omega,\mathbf{q})=&\frac{\pi}{\hbar\omega\Omega_\text{tot}}\sum_{l \neq 0}
\delta(\omega-\omega_{l0})\\
&\qquad\times \bra*{\Psi_0}J^a(\mathbf{q})\ket*{\Psi_l}\bra*{\Psi_l}
J^b(-\mathbf{q})\ket*{\Psi_0},
\end{split}
\end{equation}
where $\hbar\omega_{l0}=E_l-E_0$ and $\Omega_\text{tot}$ is the total volume of the system.
Multiplying by $\omega$, integrating over positive frequencies and using the closure relation
$\sum_{l\neq 0}\ket*{\Psi_l}\bra*{\Psi_l}=1-\ket*{\Psi_0}\bra*{\Psi_0}$, we obtain
\begin{equation}\label{eq_j_fluc}
\int_0^\infty \omega\sigma^\text{H}_{ab}(\omega,\mathbf{q})d\omega=\frac{\pi}{\hbar}
\mathcal{J}_{ab}(\mathbf{q}),
\end{equation}
where we have defined
\begin{equation}\label{eq_sigma_J}
\mathcal{J}_{ab}(\mathbf{q})=\frac{1}{\Omega_\text{tot}}
\langle J^a(\mathbf{q}) ; J^b(-\mathbf{q}) \rangle,
\end{equation}
and 
\begin{equation}\label{eq_cumulant}
   \langle A ; B \rangle \equiv \bra*{\Psi_0}AB\ket*{\Psi_0}
   -\bra*{\Psi_0}A\ket*{\Psi_0}\bra*{\Psi_0}B\ket*{\Psi_0}
\end{equation}
is the second cumulant of any two operators $A$ and $B$~\cite{doi:10.1143/JPSJ.17.1100}.
Eq.~(\ref{eq_j_fluc}) is the zero-temperature fluctuation-dissipation theorem~\cite{R_Kubo_1966} 
applied to the current-density (see Appendix~\ref{app_loc}), and tells us that the 
first frequency moment of the absorptive conductivity at wave vector $\mathbf{q}$ 
is the equal-time second cumulant of the current-density evaluated at the same wave vector. Since 
the current operator is well defined both in molecules and crystals, 
Eq.~(\ref{eq_j_fluc}) holds in general.

We now define the chirality index $g_0$ as the pseudoscalar
part of the first-order-in-$\mathbf{q}$
contribution to $\mathcal{J}_{ab}(\mathbf{q})$,
\begin{equation}\label{eq_g_general}
g_0=-\frac{1}{2e^2}\epsilon_{abc}\frac{\partial\Im \mathcal{J}_{ab}(\mathbf{q})}{\partial q_c}
\Big|_\mathbf{q=0},
\end{equation}
where we have used  
the fact that $\mathcal{J}_{ab}(\mathbf{q})^*=\mathcal{J}_{ba}(\mathbf{q})$, meaning that
$\Re\mathcal{J}_{ab}$ and $\Im\mathcal{J}_{ab}$ are, respectively, symmetric and antisymmetric 
under $a\leftrightarrow b$ exchange. This allows us to write 
$\epsilon_{abc}\mathcal{J}_{ab}=i\epsilon_{abc}\Im \mathcal{J}_{ab}$, which we have used 
in Eq.~(\ref{eq_g_general}).
The definition given by Eq.~(\ref{eq_g_general}) 
applies equally to molecules and solids (we will show in the next section that Hansen's
definition given by Eq.~(\ref{eq_go_gL_gs}) is recovered in the molecular limit). We note that the 
disconnected part of the cumulant, second term on the 
right-hand side of Eq.~(\ref{eq_cumulant}), does not 
contribute to $g_0$ because  $\langle \mathbf{J}(\mathbf{q=0}) \rangle=0$ in equilibrium; therefore, 
$\langle J^a(\mathbf{q}) \rangle \langle J^b(-\mathbf{q})\rangle =\mathcal{O}(q^2)$.

Taking the gradient with respect to $q_c$ of Eq.~(\ref{eq_j_fluc}),
contracting the result with the Levi-Civita
symbol and employing the convention 
given by Eq.~(\ref{eq_sigma_deriv})
in order to write 
$\epsilon_{abc}\partial\sigma^\text{H}_{ab}(\omega,\mathbf{q})/\partial q_c|_\mathbf{q=0}=i\epsilon_{abc}\Re\sigma_{abc}(\omega)$,
we obtain the exact sum rule 
\begin{equation}\label{eq_sum_rule}
\frac{1}{2}\epsilon_{abc}\int_0^\infty \omega\Re\sigma_{abc}(\omega)d\omega=-\frac{\pi e^2}{\hbar}g_0.
\end{equation}
This means that the frequency-weighted integral of the natural circular dichroism
is fixed by the pseudoscalar part of the first-order-in-$\mathbf{q}$ contribution to the second cumulant of the current density, 
which we identify, following Hansen's~\cite{Hansen1977HigherorderSR} 
and Caldwell's~\cite{Caldwell01021977} work, with the bulk chirality index of the system.
In the rest of this section we show that, in molecules, $g_0$ reduces to 
the correlation between the total velocity and angular momentum, recovering 
Eq.~(\ref{eq_go_gL_gs}). In addition, in crystals within the Kohn-Sham approximation, 
it reduces to our $\tilde{g}_0$ as defined in Eq.~(\ref{eq_g0}).
\subsection{Molecules}\label{sec_molecules}
In a finite system, like a molecule, $\mathbf{J}(\mathbf{q})$ given 
by Eq.~(\ref{eq_current}) can be expanded 
in terms of well-defined operators. At first order in the wave vector $\mathbf{q}$, we obtain the following
familiar expression in terms of molecular multipoles,~\cite{barron2004molecular,PhysRevB.82.245118,SciPostPhys.14.5.118}
\begin{equation}\label{eq_j_mol}
J^a(\mathbf{q})=-eV^a+iq_c
\left( eQ^{ac}+\epsilon_{acd}M^d\right) +\mathcal{O}(q^2).
\end{equation}
The three contributions on the right-hand side are, respectively, the 
electric-dipole, where $\mathbf{V}$ is the total velocity, the 
electric-quadrupole, with $Q^{ac}=\frac{1}{4}\sum_i 
\left( \{ r_i^a,v_i^c \} + \{ r_i^c,v_i^a \} \right)$, and 
the magnetic-dipole, $\mathbf{M}=-\frac{e}{2}\boldsymbol{\mathcal{L}}$, 
where the latter includes the orbital and the spin contributions as indicated by Eq.~(\ref{eq_m_total}).
Upon contraction 
with the Levi-Civita symbol $\epsilon_{abc}$,
the electric-quadrupole term drops out and we are left with 
$\epsilon_{abc}\partial_{q_c}J^a(\mathbf{q})|_\mathbf{q=0}=-2iM^b=ie\mathcal{L}^b$. Similarly, 
$\epsilon_{abc}\partial_{q_c}J^b(\mathbf{-q})|_\mathbf{q=0}=ie\mathcal{L}^a$. Therefore, inserting 
Eq.~(\ref{eq_j_mol}) into Eq.~(\ref{eq_g_general}), we find
\begin{equation}\label{eq_G0_Omega}
\begin{split}
\Omega_\text{tot}g_0=\Re\langle V^a;\mathcal{L}^a \rangle=\Re\bra*{\Psi_0}V^a\mathcal{L}^a\ket*{\Psi_0}=G_0.
\end{split}
\end{equation}
This is exactly Hansen's expression given in Eq.~(\ref{eq_go_gL_gs}) and it means that, in a finite system, 
the chirality index is the mixed second cumulant of the velocity and angular momentum.
Since $\bra*{\Psi_0}\mathbf{V}\ket*{\Psi_0}=0$, Hansen's expectation value is already the cumulant.
We note that this expression is manifestly 
origin independent. A translation $\mathbf{r}\to\mathbf{r}+\mathbf{R}$, where $\mathbf{R}$ is 
any real-space vector, sends $\mathbf{L}\to\mathbf{L}+\mathbf{R}\times\mathbf{V}$ and changes $G_0$ in 
Eq.~(\ref{eq_G0_Omega}) by $\epsilon_{abc}R^b\Re\langle V^a; V^c \rangle=0$.

For randomly oriented molecules in solution, we can expect the contribution 
of each molecule to be independent of the rest, i.e., $g_0=N G_0$, where $N$ 
is the number of molecules per unit volume.
Eq.~(\ref{eq_sum_rule}) then becomes
\begin{equation}\label{eq_mol_solution}
   \frac{1}{2}\epsilon_{abc} \int_0^\infty \omega  \Re\sigma_{abc}(\omega)d\omega
   =-\frac{e^2\pi N}{\hbar} G_0,
\end{equation}
where $G_0$ includes  both spin and orbital magnetic moments, 
see Eq.~(\ref{eq_go_gL_gs}). 
Note that Eq.~(\ref{eq_mol_solution}) is a particular case ($k=1$) of more general sum rules
for the moments of the rotatory strength, see Eq.~(\ref{eq_Rk}). To see this, let us consider
Rosenfeld's expression~\cite{Rosenfeld1929,RevModPhys.9.432} for the 
natural optical rotation of randomly oriented 
molecules,
\begin{equation}\label{eq_ross}
\frac{1}{2}\epsilon_{abc}\Im\sigma_{abc}(\omega)=\frac{4 N\omega}{\hbar}\sum_{l\neq 0}\frac{R_{l}}{\omega^2_{l0}-\omega^2},
\end{equation}
where $R_{l}$ is given by Eq.~(\ref{eq_start});
note that 
the spin can be included by following the prescriptions 
of Sec.~\ref{sec_spin}.
A direct comparison between Eq.~(\ref{eq_kk}) and Eq.~(\ref{eq_ross}) yields~\cite{PhysRevB.13.5303}
\begin{equation}\label{eq_delta}
\frac{1}{2}\epsilon_{abc}\Re\sigma_{abc}(\omega)=-\frac{2\pi N}{\hbar}\sum_{l\neq 0}R_{l}\delta(\omega-\omega_{l0}),\quad\text{for }\omega>0,
\end{equation}
where $\hbar\omega_{l0}=E_l-E_0$. From Eq.~(\ref{eq_delta}), we deduce the following sum rules for
every $k$ for which the integral converges,
\begin{equation}\label{eq_sumrule}
\frac{1}{2}\epsilon_{abc}\int_0^\infty \omega^k \Re\sigma_{abc}(\omega)d\omega
= -\frac{2\pi N}{\hbar^{k+1}}\mathcal{R}^{(k)},
\end{equation}
where $\mathcal{R}^{(k)}$ is Eq.~(\ref{eq_Rk}) with $\mathbf{m}_L$ replaced by the total 
$\mathbf{m}$ of Eq.~(\ref{eq_m_total}).
For $k=1$, Eq.~(\ref{eq_sumrule}) immediately 
recovers Eq.~(\ref{eq_mol_solution}) through Eq.~(\ref{eq_go_gL_gs}).
Note that Condon's sum rule is recovered for $k=0$,
\begin{equation}
   \frac{1}{2}\epsilon_{abc} \int_0^\infty \Re\sigma_{abc}(\omega)d\omega
   =-\frac{2\pi N}{\hbar}\mathcal{R}^{(0)}=0.
\end{equation}
For $k=-2$, Eq.~(\ref{eq_kk}) at $\omega\to0$ gives the familiar static limit,
\begin{equation}\label{eq_k_mius2}
\begin{split}
\frac{1}{2}\epsilon_{abc}\int_0^\infty\frac{\Re\sigma_{abc}(\omega)}{\omega^2}d\omega
&=-\frac{\pi}{4}\epsilon_{abc}\lim_{\omega\to0}\frac{\Im\sigma_{abc}(\omega)}{\omega}\\
&=-2\pi N\hbar\,\mathcal R^{(-2)},
\end{split}
\end{equation}
i.e., the natural circular dichroism spectrum weighted by $\omega^{-2}$ yields the static natural optical
rotation, which is proportional to $\sum_l R_{l}/\omega_{l0}^2$~\cite{RevModPhys.9.432}.
For $k=2$ the $\mathcal{R}^{(2)}$ moment vanishes for local potentials~\cite{Hansen1977HigherorderSR}, 
while $k=3$ yields another nonvanishing ground-state quantity that we do not consider in this work, $\mathcal{R}^{(3)}$, which  involves the
forces induced by the nuclei on the electrons. Among
these moments, $k=1$ is the one that is linked, through the fluctuation-dissipation theorem, to
the equal-time second cumulant of the current density, as shown in Eq.~(\ref{eq_j_fluc}).
\subsection{Crystals in the Kohn-Sham picture}
In crystals with periodic boundary conditions, the derivation of the previous section
cannot be repeated directly, since both the rotatory strengths given by 
Eq.~(\ref{eq_start}) and the
multipolar expansion of Eq.~(\ref{eq_j_mol}) involve the position operator. Instead, we will consider
the Bloch representation of Eq.~(\ref{eq_j_fluc}).
We work within the Kohn-Sham picture and consider 
an insulator.
For $\omega>0$, the Hermitian (absorptive) part of the conductivity  
obeys the following Kubo-Greenwood formula~\cite{PhysRevB.82.245118}, 
which is the Kohn-Sham counterpart of Eq.~(\ref{eq_Kubo_exact}),
\begin{equation}\label{eq_abH}
\begin{split}
\sigma^\text{H}_{ab}(\omega,\mathbf{q})=&\frac{\pi}{\hbar\omega}
\int_\mathbf{k}\sum_{m\in\mathcal{V}}\sum_{n\notin\mathcal{V}}
\delta(\omega-\omega_{n\mathbf{k+q},m\mathbf{k}})\\
&\times\bra*{u_{m\mathbf{k}}}(H_\mathbf{k,q}^{A_a})^\dagger\ket*{u_{n\mathbf{k+q}}}
\bra*{u_{n\mathbf{k+q}}}H_\mathbf{k,q}^{A_b}\ket*{u_{m\mathbf{k}}},
\end{split}
\end{equation}
where $\hbar\omega_{n\mathbf{k+q},m\mathbf{k}}=\varepsilon_{n\mathbf{k+q}}-\varepsilon_{m\mathbf{k}}$ and
$H_\mathbf{k,q}^{A_b}(\mathbf{r},\mathbf{r}')=e^{-i(\mathbf{k+q})\cdot \mathbf{r}}(\partial H/\partial A_b)e^{i\mathbf{k\cdot r}'}$ is the
cell-periodic first-order Hamiltonian for a monochromatic vector potential  
$A_b(\mathbf{r})=A_b(\mathbf{q})e^{i\mathbf{q\cdot r}}$, where $b$ is the Cartesian direction.
Note that Eq.~(\ref{eq_abH}) neglects
self-consistent field (SCF) contributions from the vector potential, since 
$H_\mathbf{k,q}^{A_b}$ represents only the bare perturbation 
(we will comment on this
approximation at the end of this section). The first-order Hamiltonian 
$H^{A_b}_\mathbf{k,q}$ is related to the current-density operator~\cite{PhysRevB.98.075153} via
$J^b_{\mathbf{k,-q}}=-H_\mathbf{k,q}^{A_b}$, which reduces to the (minus) velocity operator 
at $\mathbf{q=0}$, with  $J^b_\mathbf{k}=-\frac{e}{\hbar} \partial_b H_\mathbf{k}$.
For spinor wave functions, $H_\mathbf{k,q}^{A_a}$ also contains the spin coupling to the 
magnetic field $\mathbf{B}=\nabla\times \mathbf{A}$, such that~\cite{YAFET19631} 
\begin{equation}
    H_\mathbf{k,q}^{A_a}= \frac{e}{\hbar}\int_0^1  \partial_a H_{\mathbf{k}+t\mathbf{q}}dt
    -\frac{ig_s e\hbar}{4m_e}\epsilon_{abc}q_b\sigma^c,
\end{equation}
where the first contribution on the right-hand side describes the orbital contribution of a vector potential
coupling to a Hamiltonian and follows the straight-line path convention of 
Essin \textit{et al.}~\cite{PhysRevB.81.205104,PhysRevLett.87.087402,PhysRevX.9.021050}. 
The second contribution, on the other hand, is the magnetization current of the spin moments that
was also included implicitly in Sec.~\ref{sec_exact}.

Going back to Eq.~(\ref{eq_abH}), we note that for the first moment ($k=1$)
the $\omega$ factor cancels the $1/\omega$
factor appearing on the right-hand side of
Eq.~(\ref{eq_abH}). By writing the sum over empty states as $Q_\mathbf{k+q}=1-P_\mathbf{k+q}$, 
we obtain~\cite{doi:10.1073/pnas.2405837122,PhysRevResearch.7.023158}
\begin{equation}\label{eq_sigma_ab}
\int_0^\infty\omega\sigma^\text{H}_{ab}(\omega,\mathbf{q})d\omega=
\frac{\pi}{\hbar}\int_\mathbf{k}\Tr\left[
P_\mathbf{k}(H_\mathbf{k,q}^{A_a})^\dagger Q_\mathbf{k+q}H^{A_b}_\mathbf{k,q}
\right],
\end{equation}
which is the Kohn-Sham version of Eq.~(\ref{eq_j_fluc}). The right-hand side of 
Eq.~(\ref{eq_sigma_ab}) is, 
up to the prefactor $\pi/\hbar$,
the second cumulant of the current density in the Kohn-Sham approximation. In fact, 
for a Slater determinant $\Phi$, the second cumulant of
any two one-body
operators, $A=\sum_i a_i$ and $B=\sum_ib_i$, reduces to
$\langle A; B\rangle=\Tr(PaQb)$, which follows from Eq.~(\ref{eq_expand}).
By taking the gradient with respect to the wave vector $q_c$
on both sides and contracting the result with the Levi-Civita symbol, 
we obtain the following identity (see Appendix~\ref{app_sum} for more details on the derivation),
\begin{equation}\label{eq_k1_crystals}
\frac{1}{2}\epsilon_{abc}\int_0^\infty \omega\Re\sigma_{abc}(\omega)d\omega=
-\frac{\pi e^2}{\hbar}\tilde{g}_0,
\end{equation}
where $\tilde{g}_0$ is the bulk chirality index
as defined by Eq.~(\ref{eq_g0}). This provides a formal and independent derivation of  $\tilde{g}_0$, which 
we had already obtained in Secs.~\ref{sec_bloch} and \ref{sec_spin} from Hansen's molecular expression
through the substitution $Pr^aQ\to-iP_\mathbf{k}(\partial_aP_\mathbf{k})Q_\mathbf{k}$.

Note that Eq.~(\ref{eq_k1_crystals}) should be interpreted as relating two Kohn-Sham quantities, where
the $\sigma_{abc}(\omega)$ on the left-hand side lacks self-consistent field contributions.
The exact sum rule is Eq.~(\ref{eq_sum_rule}), where the 
$\omega$-weighted frequency integral of the 
exact circular dichroism equals the exact bulk chirality index $g_0$, evaluated with the exact ground state.
The difference
between the exact quantity
and $\tilde{g}_0$ therefore
measures the validity of the Kohn-Sham approximation.
\section{Results}\label{sec_results}
We have implemented the bulk chirality index $\tilde{g}_0$, as given by Eq.~(\ref{eq_g0}), 
in a custom version of \textsc{abinit}~\cite{Verstraete2025}.
In this section, we apply it to several 
molecules and crystals. In some cases, we compare it directly with the zero-frequency limit of the natural optical activity, which we compute 
by means of the linear-response implementation available in
the \textsc{abinit} package~\cite{PhysRevLett.131.086902}.
Natural optical rotation has historically been used as an optical probe for chirality, 
in particular for molecules in solution~\cite{barron2004molecular}, i.e.,
the randomly oriented cases we have considered 
in Sec.~\ref{sec_molecules}. 
Note that unless the molecules themselves are chiral, Eq.~(\ref{eq_ross}) vanishes identically.

For the first three cases studied here, i.e., the H$_2$O$_2$ molecule, the hypothetical 
CHX$_1$X$_2$X$_3$ molecule and the NaCl$_\lambda$Br$_{1-\lambda}$O$_3$ crystal, we have considered only the 
orbital contribution to the chirality index and, therefore, $\tilde{g}_0=\tilde{g}_L$ in such cases. 
For trigonal selenium we include the spin part and discuss its relevance.
The employed computational parameters and additional details are given in Appendix~\ref{app_comp}.
\subsection{The H$_2$O$_2$ molecule}
The natural optical rotation of the H$_2$O$_2$ molecule has been a subject of several 
studies~\cite{RUUD2002533,10.1063/1.1461816}, in particular because
it exhibits an accidental zero of the optical rotatory parameter for a given  
 dihedral H--O--O--H angle while the structure remains unequivocally chiral.
We define the zero-frequency limit of the optical rotatory parameter~\cite{Rosenfeld1929} as 
$\beta=-\frac{2}{3}\hbar\mathcal{R}^{(-2)}$, see also 
Eq.~(\ref{eq_k_mius2}).~\footnote{This sign convention is opposite to that of Rosenfeld's
theory~\cite{Rosenfeld1929} as given by Condon~\cite{RevModPhys.9.432}.}

\begin{figure}[t]
	\includegraphics[width=\columnwidth]{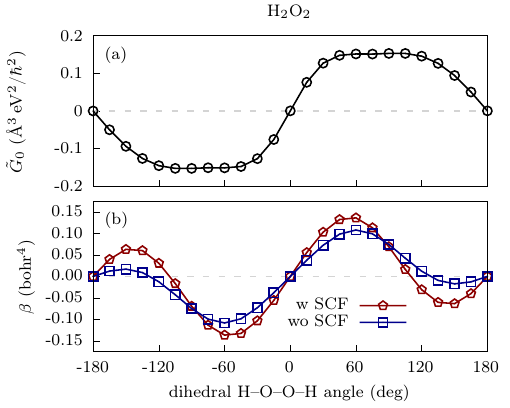}
	\caption{Evolution of the chirality index $\tilde{G}_0$, shown in panel (a), and the rotatory
    parameter $\beta$, shown in panel (b), of the 
    H$_2$O$_2$ molecule as a function of its dihedral H--O--O--H angle. The rotatory parameter is shown 
    both when the calculations are performed with (w) and without (wo) self-consistent field (SCF) contributions. 
    For either case $\beta$ crosses zero at dihedral angles where the molecule is chiral, and 
     takes both signs for a structure with a well-defined handedness, 
     whereas $\tilde{G}_0$ has a definite sign for each enantiomorph. 
     Solid lines are a guide to the eye.}
	\label{fig_h2o2}
\end{figure}

We show in Fig.~{\ref{fig_h2o2}} the evolution of the chirality index $\tilde{G}_0$  
and the rotatory parameter $\beta$ as a function of the dihedral H--O--O--H angle
in the H$_2$O$_2$ molecule. For the natural 
optical activity, we report the calculations including and neglecting self-consistent field (SCF)
contributions to the optical response. 
As we can see from Fig.~{\ref{fig_h2o2}}, both the chirality index $\tilde{G}_0$ and the optical rotatory
parameter $\beta$ vanish at the dihedral angles $\phi=\ang{-180}$, $\ang{0}$ 
and $\ang{180}$, exactly where the H$_2$O$_2$ molecule becomes achiral,  and have the 
same magnitude but opposite sign for the $\pm\phi$ structures.
This is expected as $\tilde{G}_0$ and $\beta$ are, by construction, 
pseudoscalar quantities and the $\pm\phi$ structures describe the two enantiomorphs of the H$_2$O$_2$ molecule, i.e., one is the mirror image of the other (all structures for the H$_2$O$_2$ molecule with 
$\ang{0}<\phi<\ang{180}$
share the same handedness, and those with $\ang{-180}<\phi<\ang{0}$
the opposite one).
However, the $\beta$ parameter 
vanishes for some intermediate dihedral angles, both with and without SCF contributions. From our data, 
we estimate that the accidental zero occurs at $\abs{\phi}\sim\ang{110}$ and $\abs{\phi}\sim\ang{128}$, respectively, 
for the calculations
that include and neglect SCF contributions, which is in good agreement with previous
calculations~\cite{RUUD2002533,POLAVARAPU2000595}.
The $\tilde{G}_0$ chirality index, on the other hand, 
does not exhibit such accidental chiral zeros here and, unlike $\beta$, is sign-definite for a given 
enantiomorph of the H$_2$O$_2$ molecule for the particular path we have considered,
irrespective of further structural details like the dihedral angle. 
\subsection{Unavoidable chiral zeros in the hypothetical CHX$_1$X$_2$X$_3$ molecule}
We have seen in the previous section that the chirality index $\tilde{G}_0$ is sign-definite
for a given 
enantiomorph of the H$_2$O$_2$ molecule for the particular structural path we have considered.
There are, however, situations in which chiral zeros are unavoidable for any chirality
descriptor that transforms as a pseudoscalar~\cite{RevModPhys.71.1745},
a class to which our chirality index $\tilde{G}_0$ belongs.

Already in 1890 Crum Brown noted that ``the optical activity of
a given compound containing an asymmetric atom of
carbon depends upon the amount of difference in character 
among the four radicals united to the asymmetric
carbon atom''~\cite{Brown_1891}, and observed that it vanishes whenever
two of them become equal. He then posed this question, which remains
open today~\cite{SPALDIN2026100581} more than a hundred years later:
``How are we to measure this difference
of character?''

\begin{figure}[t]
	\includegraphics[width=\columnwidth]{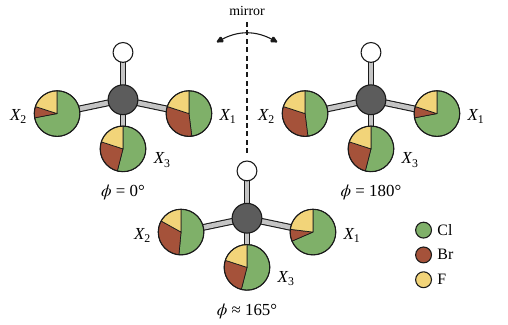}\\
	\includegraphics[width=\columnwidth]{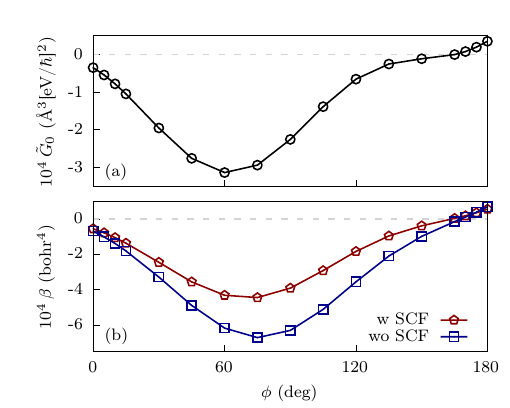}
	\caption{The top panel shows a cartoon illustrating the hypothetical CHX$_1$X$_2$X$_3$ molecule, where 
    the structures described by $\phi=\ang{0}$ and $\phi=\ang{180}$ are related by a mirror
    symmetry operation
    (see Eq.~(\ref{eq_xrot}) for the definition of the parameter $\phi$). At $\phi\simeq\ang{165}$, the molecule
    is still chiral but the chirality index $\tilde{G}_0$ vanishes. The bottom panel shows the evolution of $\tilde{G}_0$ and the rotatory parameter $\beta$, where the latter is calculated with (w) and without (wo) SCF
    contributions. Since both $\tilde{G}_0$ and $\beta$ are pseudoscalar objects, they vanish at
    some
    $\phi\in(\ang{0},\ang{180})$. Solid lines are a guide to the eye.}
	\label{fig_swap}
\end{figure}

Here we consider the hypothetical CHX$_1$X$_2$X$_3$  molecule, where 
the X$_i$ atoms, with $i\in\{1,2,3\}$, are an ``alchemical mixture''~\cite{SCHAROCH2014358}
of Cl, Br and F elements. 
We consider an ideal 
tetrahedral geometry where the C--H bond is parallel to the $z$-axis and the X$_i$ atoms are related by a 
$C_3$ symmetry operation, see the top panel of Fig.~\ref{fig_swap}. In all of our calculations, the spatial arrangement of the atoms
remains fixed, while we study a path in chemical space by changing how much each atomic 
species contributes to each site. This is, essentially, the thought experiment proposed by 
Crum Brown in 1890~\cite{Brown_1891} put into practice. 

In particular, each site is represented by the alchemical mixture 
$\mathbf{X}_i=(1-\lambda_{\text{Br},i}-\lambda_{\text{F},i},\lambda_{\text{Br},i},\lambda_{\text{F},i})$, where $\lambda$ can vary from $0$ (such element is missing) to $1$ (pure element). The pair 
$\mathbf{x}_i=(\lambda_{\text{Br},i},\lambda_{\text{F},i})$ is all we need to describe our structure, where the 
molecule becomes achiral only if two of the $\mathbf{x}_i$ are equal. We then consider the following 
parametrization,
\begin{equation}\label{eq_xrot}
\begin{split}
\mathbf{x}_1(\phi)&=\mathbf{x}_0+r(\cos\phi,\sin\phi),\\
\mathbf{x}_2(\phi)&=\mathbf{x}_0-r(\cos\phi,\sin\phi),\\
\mathbf{x}_3(\phi)&=\mathbf{x}_0+\mathbf{r}_0,
\end{split}
\end{equation}
described exclusively by the $\phi$ angle, with 
$\ang{0}\leq \phi\leq \ang{180}$, while the other parameters are kept fixed at 
$\mathbf{x}_0=(0.2,0.2)$, $r=0.12$ and $\mathbf{r}_0=(0.06,0)$. The structures given by $\phi=\ang{0}$ and 
$\phi=\ang{180}$ are related by a mirror symmetry and must exhibit both the same 
NOA and the same chirality index $\tilde{G}_0$ in magnitude but with opposite sign.
Since our path described by the parameter $\phi$ is designed to connect the initial and the final structures
while remaining at all instances chiral, the rotatory parameter $\beta$ describing the NOA and the 
chirality index $\tilde{G}_0$ necessarily cross zero at some point~\cite{RevModPhys.71.1745}.

We show in Fig.~\ref{fig_swap} the evolution of the rotatory parameter $\beta$
and the chirality index $\tilde{G}_0$ as a function of the angle $\phi$. The calculations
for the NOA are performed both including and neglecting SCF contributions, so that it is clear that the 
accidental zero does not originate from local-field effects: it is unavoidable by construction.
As expected, both pseudoscalars, $\beta$ and $\tilde{G}_0$, acquire the same value in magnitude with opposite
sign for the structures related by a mirror symmetry operation, described by $\phi=\ang{0}$ and $\phi=\ang{180}$.
Our data show that the computed values for $\beta$ and $\tilde{G}_0$ are very small in magnitude 
(for a comparison, see the results for the H$_2$O$_2$ molecule of the previous section) and follow a similar trend,
changing sign for a given value of $\phi$ between $\ang{160}$ and $\ang{170}$.

The reason why such a chiral zero is unavoidable is clear: 
for the molecule to become achiral two 
scalar conditions need to be fulfilled
simultaneously, $\lambda_{\text{Br},i}=\lambda_{\text{Br},j}$ and
$\lambda_{\text{F},i}=\lambda_{\text{F},j}$ for some pair $i\neq j$ (i.e.,
$\mathbf{x}_i=\mathbf{x}_j$), while the chirality index  $\tilde{G}_0$
vanishes whenever the single condition 
$\tilde{G}_0(\mathbf{x}_1,\mathbf{x}_2,\mathbf{x}_3)=0$ is fulfilled.

NOA exemplifies the situation perfectly: the whole 
tensor contains irreducible components $l=0,1,2$ that transform, respectively, as a pseudoscalar,
a polar vector and a rank-2 symmetric traceless pseudotensor~\cite{10.1063/1.433207}.
The rotatory parameter $\beta$ considers just the 
isotropic $l=0$ part of the NOA and needs to vanish at some intermediate
value of $\phi$ connecting the two mirror
images given by $\phi=\ang{0}$ and $\phi=\ang{180}$. The $l=1$ and $l=2$ parts, however, need not vanish.~\footnote{Only the components that are odd under the mirror that relates the $\phi=\ang{0}$ and $\phi=\ang{180}$
structures are forced to cross zero, and each component does so at its own value of $\phi$.}

A multi-component chirality index~\cite{RevModPhys.71.1745,SPALDIN2026100581}
could avoid the chiral zeros that are unavoidable for any pseudoscalar
index such as $\tilde{G}_0$, since its components need not vanish
simultaneously.

\subsection{The NaCl$_\lambda$Br$_{1-\lambda}$O$_3$ crystal}
We now turn our attention to solids with periodic boundary conditions,
where our bulk formulation of the chirality index $\tilde{g}_0$
as given by Eq.~(\ref{eq_g0}) becomes essential. In particular, we consider the 
NaClO$_3$ and the NaBrO$_3$ crystals, which crystallize in the space group $P2_1 3$ (No.~198),
a Sohncke group that allows chiral structures.
Despite having the same structural handedness, NaClO$_3$ and NaBrO$_3$ are known to exhibit 
opposite senses of
optical rotation~\cite{Marbach1854,ABRAHAMS1977515,ChandrasekaranMohanlal1976}. 
Chandrasekhar and Madhava showed~\cite{ChandrasekharMadhava1967} that the
optical rotation of both crystals can be described as the difference of two contributions
of opposite sign. For the same structural configuration, the positive (negative)
contribution dominates in NaClO$_3$ (NaBrO$_3$), resulting, in their convention,
in a positive (negative) rotation. The sign of the rotation is therefore determined by the balance of 
different
electronic contributions, rather than by the 
structural handedness alone~\cite{https://doi.org/10.1107/S0021889886089823}.

Chirality measures based on the arrangement of atoms in space, like the continuous chirality measure
or the Hausdorff distance, give, by construction, the same sense of chirality for both NaClO$_3$ and 
NaBrO$_3$. Conversely, these structural measures would sense no chirality at all if applied to 
the hypothetical molecule of the previous section. The question here is whether our
(electronic) $\tilde{g}_0$ chirality
index can capture the fact that both NaClO$_3$ and 
NaBrO$_3$ possess the same structural handedness even if the sign of the optical rotation differs.

\begin{figure}[t]
	\includegraphics[width=\columnwidth]{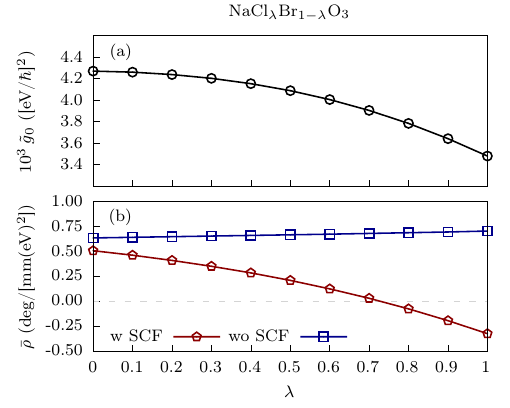}
	\caption{Evolution of (a) the bulk chirality index $\tilde{g}_0$ and (b) the zero-frequency limit
    of the optical rotatory power $\bar{\rho}$ as a function of the $\lambda$ parameter that controls the 
    chemical substitution ($\lambda=1$ describes pure NaClO$_3$). Calculations are done for the fixed experimental structure of NaClO$_3$. The optical rotation $\bar{\rho}$ is computed with (w) and without (wo) SCF contributions. Our results show that the latter are responsible for the sign flip of $\bar{\rho}$, while 
    $\tilde{g}_0$ correctly keeps its sign along the whole path.
    Solid lines are a guide to the eye.}
	\label{fig_naclo3}
\end{figure}

We show in Fig.~\ref{fig_naclo3} the evolution of $\tilde{g}_0$ and the zero-frequency limit of 
the optical rotatory power $\bar{\rho}$ 
of the NaCl$_\lambda$Br$_{1-\lambda}$O$_3$ crystal as a function of the $\lambda\in[0,1]$ parameter, for the
fixed experimental structure of NaClO$_3$ (this means that all 
the effects studied here are electronic in origin and come exclusively from the substitution of the
Cl atom with Br).
Note that our convention for positive and negative rotation differs from that of 
Chandrasekhar and Madhava and, therefore, the fact that pure NaClO$_3$ (NaBrO$_3$) has negative (positive)
optical rotation in Fig.~\ref{fig_naclo3}
agrees with their results. Our results show that the chirality index remains positive along the whole 
chemical path from  NaClO$_3$ to NaBrO$_3$, correctly assigning the same sense of handedness to both structures.
The optical activity changes sign when SCF contributions are taken into account, consistent with experiment, while our non-SCF calculations show an almost invariant value of $\bar{\rho}$ 
irrespective of the $\lambda$ parameter that controls the mixture of Cl and Br atoms. This suggests that 
local-field effects are at the origin of the sign flip of the
optical rotation~\cite{https://doi.org/10.1107/S0021889886089823}.

As a final remark, we note that even though the calculated optical rotation of pure NaClO$_3$ agrees in sign with the experiments, our calculated value 
underestimates the experimental measurements 
by a factor of~$\sim 2$~\cite{ChandrasekharMadhava1967}.
In addition, whether the exact (many-body) chirality index $g_0$ retains its sign along the studied
path from NaClO$_3$ to NaBrO$_3$ is an open question. While interesting, addressing 
both questions falls beyond the scope of the present work.

\subsection{Trigonal selenium: orbital, spin one-body and spin two-body contributions}
For our last example, we focus on trigonal selenium, a prototypical chiral crystal with a well-defined
helical structure. We report in Table~\ref{tab_se} our results for the calculated chirality index $\tilde{g}_0$ for both enantiomorphs with space groups $P3_1 2 1$ (No.~152) and $P3_2 2 1$ (No.~154).
Table~\ref{tab_se} shows the total chirality index $\tilde{g}_0$, the orbital
part $\tilde{g}_L$ and the spin
contribution $\tilde{g}_\sigma$. For the latter, we report independently the 
one-body and the two-body contributions
to the spin term given, respectively, by the first and second lines of 
Eq.~(\ref{eq_g_spin}). Note that, within the KS approximation, the 
two-body term reduces to its exchange part.

Our results show that the orbital contribution $\tilde{g}_L$ clearly dominates over 
the spin term $\tilde{g}_\sigma$. This is consistent with the fact that, in a nonmagnetic system, 
$\tilde{g}_\sigma$ 
arises
entirely from spin-orbit coupling, which is moderate in trigonal selenium. 
In particular, the orbital part alone exceeds
the total chirality index $\tilde{g}_0$ in magnitude, 
while the spin contribution enters only as a small correction of opposite sign. We note that the spin term 
arises from a partial cancellation of the one-body and the two-body terms, which have 
comparable magnitudes but opposite signs.

Finally, we observe that our results for the $P3_1 2 1$ and $P3_2 2 1$ structures have
the same magnitudes but opposite signs, consistent with the fact that $\tilde{g}_0$, 
and each of its individual contributions $\tilde{g}_L$ and $\tilde{g}_\sigma$ (including the 
individual one-body
and exchange terms), are pseudoscalar quantities that change sign under
any improper operation. %inversion symmetry.
\begin{table}[t]
	\caption{Bulk chirality index $\tilde{g}_0$ of the two enantiomorphs of trigonal Se and its
	decomposition into orbital $\tilde{g}_L$ and spin
	$\tilde{g}_\sigma=\tilde{g}^{(1)}_\sigma+\tilde{g}^{(2)}_\sigma$ parts, where
	$\tilde{g}^{(1)}_\sigma$ and $\tilde{g}^{(2)}_\sigma$ are the one-body and two-body (exchange)
	terms of Eq.~(\ref{eq_g_spin}). Values are given in units of $10^{-3}$~eV$^2/\hbar^2$.}
	\label{tab_se}
	\begin{ruledtabular}
		\begin{tabular}{l*{5}{S[table-format=-2.2]}}
			& {$\tilde{g}_0$} & {$\tilde{g}_L$} & {$\tilde{g}_\sigma$}
			& {$\tilde{g}^{(1)}_\sigma$} & {$\tilde{g}^{(2)}_\sigma$} \\ 
            \midrule
			$P3_1 2 1$ & -23.71 & -23.98 &  0.27 & -0.71 &  0.98 \\
			$P3_2 2 1$ &23.71   & 23.98  & -0.27 &  0.71 & -0.98
		\end{tabular}
	\end{ruledtabular}
\end{table}

\section{Conclusions}\label{sec_conclusions}
We have extended the definition of the first nonvanishing 
chirality index, as proposed by Hansen and Caldwell
in molecules in 1977, to periodic crystals. This chirality index is a well-defined
ground-state bulk property of solids and is related, through the fluctuation-dissipation
theorem, to the frequency-weighted integral of the natural circular dichroism.
Formally, it can be defined as the pseudoscalar part of the 
first-order-in-$\mathbf{q}$ contribution to the 
second cumulant of the current density, which reduces, in the molecular limit, to the 
correlation between the total velocity and total angular momentum of the system.
We have evaluated this chirality index, including the orbital and the spin 
contributions, within the framework of the independent-particle
Kohn-Sham (KS) picture.
We find that the orbital contribution to the chirality index is purely a two-body
object, whose exchange part we evaluate within the KS approximation, while the spin
term contains two contributions: a one-body contribution that is directly related
to the electron chirality of Refs.~\cite{PhysRevLett.130.256801,PhysRevLett.134.226401}, 
and an additional two-body term.

We have implemented the chirality index in a custom version of the  
open-source \textsc{abinit} package, and we have applied it to different test cases,
including molecules and solids.
Like any pseudoscalar, our chirality index also has
chiral zeros, i.e., it can accidentally vanish in chiral
structures. Some of these chiral zeros are unavoidable, as we have shown
with the hypothetical CHX$_1$X$_2$X$_3$ molecule.

%We note that the lifting of the chirality index $\tilde{g}_0$ from a pseudoscalar to a
%rank-2 pseudotensor, $\tilde{g}_{ab}$, is already implicit in our derivations.
%
For the sum rules,
we have considered exclusively the contraction of the $\sigma_{abc}$
tensor
with the Levi-Civita symbol, which removes all the contributions but the
isotropic $l=0$ irreducible part. Sum rules like our Eq.~(\ref{eq_k1_crystals}) should in principle
hold component by component for the $\sigma_{abc}$ tensor.
%
%For example, the $\mathcal{T}$-even part of $\sigma_{abc}$, which is antisymmetric under
%$a\leftrightarrow b$ exchange, would obey a sum rule involving a rank-2 tensor, 
%$\tilde{g}_{ab}$. The latter would contain, in addition to an isotropic  $l=0$ component,
%$l=1$ and $l=2$ contributions that are not required to vanish in achiral
%systems. The trace of $\tilde{g}_{ab}$ would then recover our
%$\tilde{g}_0$.

A natural application of the $\tilde{g}_0$ chirality index is to follow the electronic chirality across structural phase
transitions. 
For example, across an achiral-to-chiral phase transition, $\tilde{g}_0$ should
behave like an electronic order parameter, vanishing 
in the high-symmetry achiral phase and growing as $\eta^n$, where $\eta$ is the amplitude of 
the order parameter of the transition 
and $n$ is the exponent fixed by symmetry~\cite{nsft-tfs7, Bousquet_2025, Fava2025k3nio2}.
In the prototypical gyroelectric crystal Pb$_5$Ge$_3$O$_{11}$,
the structural handedness, and with it the NOA, reverses 
sign along with the polarization under an applied electric field~\cite{Iwasaki01021972}. 
The optical rotation of this material has recently been calculated 
across the $P\bar{6}\to P3$ transition~\cite{s55b-g2vt}; it would be interesting  
to check whether $\tilde{g}_0$ grows linearly with the 
polar distortion.

Our work also highlights, once again, the open question of 
how electronic and geometric measures of chirality relate to one another.
While the latter are widely used to characterize chiral structures, 
our bulk chirality index provides a complementary descriptor rooted in
the electronic ground state. This distinction may be particularly 
relevant, e.g., in improper phase transitions, where chirality emerges as a 
secondary order parameter and its electronic manifestation does not 
need to simply follow the evolution of the structural distortion~\cite{Safari-26}.
Another interesting case study is that of systems 
in which chirality arises solely from the spin configuration, i.e., crystals whose atomic
structure is achiral but whose magnetic order breaks all improper 
symmetry operations~\cite{Cheong2022magneticchirality}.

As for future work, a natural step forward is to generalize the Bloch
formulation of our chirality index $\tilde{g}_0$ to metals, where additional 
Fermi-surface-type contributions will need to be included.

\begin{acknowledgments}
E.B. and A.Z. acknowledge the Fonds de la Recherche Scientifique (FNRS) PDR project 
CHRYSALID No. 40003544, the Excellence of Science program (EOS ``ShapeME'', No. 40007525) funded by the FWO and F.R.S.-FNRS, the Consortium des \'Equipements de Calcul Intensif (C\'ECI), 
funded by the F.R.S.-FNRS under Grant No. 2.5020.11 and the Tier-1 Lucia supercomputer of the Walloon Region, infrastructure funded by the Walloon Region under the grant agreement No. 1910247.
F.G.O. acknowledges financial support from the Fonds de la Recherche Scientifique (FNRS) through the grant FNRS-CR 1.B.227.25F.
We are grateful to Aldo H. Romero for helpful comments on the manuscript.
\end{acknowledgments}

\appendix

\section{Kohn-Sham expression for $\tilde{G}_L$}\label{app_gl}
\subsection{Proof of Eq.~(\ref{eq_tilde_gl})}
The starting point is the exchange part of Eq.~(\ref{eq_tilde_GL}),
\begin{equation}
\tilde{G}_L=-\epsilon_{abc}\Re\Tr(Pv^aPr^bv^c).
\end{equation}
First, we exploit the cyclic property of the trace and move the $Pv^a$ operator from the front to the back,
\begin{equation}\label{eq_gl_app}
\begin{split}
\tilde{G}_L&=-\epsilon_{abc}\Re\Tr(Pr^bv^cPv^a)\\
&=-\epsilon_{abc}\Re\Tr(Pr^av^bPv^c),
\end{split}
\end{equation}
where we have relabeled the dummy indices $(a,b,c)\to(c,a,b)$; 
since this constitutes a cyclic permutation of indices, the Levi-Civita symbol 
is not affected. We now insert the identity $1=P+Q$ between $r^a$ and $v^b$,
\begin{equation}
\tilde{G}_L=-\epsilon_{abc}\Re\Tr(Pr^aQv^bPv^c)+\Delta.
\end{equation}
The first term is the only contribution that appears in Eq.~(\ref{eq_tilde_gl}) of the main text.
In what follows, we shall
demonstrate that the second contribution, which is given by
\begin{equation}\label{eq_delta1}
\Delta=-\epsilon_{abc}\Re\Tr(Pr^aPv^bPv^c),
\end{equation}
drops out.
We note that $\Re\Tr(o)=\Re\Tr(o^\dagger)$ for any operator $o$, meaning that
\begin{equation}
\begin{split}
\Delta&=-\epsilon_{abc}\Re\Tr(Pv^cPv^bPr^a)\\
&=-\epsilon_{abc}\Re\Tr(Pr^aPv^cPv^b)\\
&=-\epsilon_{acb}\Re\Tr(Pr^aPv^bPv^c),
\end{split}
\end{equation}
where we used the cyclic property of the trace and 
interchanged the dummy indices $b,c$ in the second and third lines, respectively.
Since $\epsilon_{acb}=-\epsilon_{abc}$,
\begin{equation}\label{eq_delta2}
\Delta=\epsilon_{abc}\Re\Tr(Pr^aPv^bPv^c).
\end{equation}
Comparing Eq.~(\ref{eq_delta1}) with Eq.~(\ref{eq_delta2}) we find that $\Delta=-\Delta$, 
implying that this contribution must vanish.
\subsection{Alternative expressions for $\tilde{G}_L$}
There are, of course, alternative ways of writing the term given by Eq.~(\ref{eq_tilde_gl}). For example,
\begin{equation}
\begin{split}
\tilde{G}_L&=\frac{1}{\hbar}\sum_{m\in\text{occ}}\sum_{l\in\text{unocc}} (\varepsilon_l-\varepsilon_m)\rho_{ml},\\
\rho_{ml}&=\epsilon_{abc}\Im\bra*{m}r^a\ket*{l}\bra*{l}r^bv^c\ket*{m},
\end{split}
\end{equation}
meaning that $\tilde{G}_L$ is the first moment of the independent-particle
rotatory strengths, $\rho_{ml}$. The Kohn-Sham expression for Eq.~(\ref{eq_Rk}) is then given by
\begin{equation}\label{eq_tilde_r1}
\tilde{\mathcal{R}}^{(1)}=\frac{e^2}{2}\sum_{m\in\text{occ}}\,\sum_{l\in\text{unocc}} (\varepsilon_l-\varepsilon_m)\rho_{ml}.
\end{equation}
In molecules, the static (non-self-consistent) natural optical rotation is, up to a constant prefactor, 
the $k=-2$ moment of the same strengths,~\cite{barron2004molecular,RevModPhys.9.432}
\begin{equation}
\tilde{\mathcal{R}}^{(-2)}=\frac{e^2}{2}\sum_{m\in\text{occ}}\,\sum_{l\in\text{unocc}}
\frac{\rho_{ml}}{(\varepsilon_l-\varepsilon_m)^2}.
\end{equation}
The two quantities therefore differ in the energy weighting controlled by the index $k$,
which makes the natural optical rotation ($k=-2$) an optical response function, while 
$\tilde{G}_L$ ($k=1$) is a ground-state property.

%%%%%%%%%%%%%%%%%%
%%%%%%%%%%%%%%%%%%

\section{Fluctuation-dissipation theorem and the localization tensor}\label{app_loc}
The fluctuation-dissipation theorem relates the dissipative part 
$\chi''_{AB}(\omega)=[\chi_{AB}(\omega)-\chi^*_{B^\dagger A^\dagger}(\omega)]/2i$ of the 
susceptibility function 
$\chi_{AB}(\omega)$ to the 
spectrum of the equilibrium
correlation function of $A$ and $B$.  At zero temperature and at equal times, the 
fluctuation-dissipation theorem reads as~\cite{R_Kubo_1966}
\begin{equation}\label{eq_fluc}
\langle A; B \rangle\equiv \langle AB \rangle -\langle A \rangle \langle B\rangle 
=\frac{\hbar}{\pi}\int_0^\infty \chi''_{AB}(\omega)\,d\omega,
\end{equation}
where we have employed the notation $\langle A ; B \rangle$ to indicate the second cumulant
of $A$ and $B$.
For the case in which both operators are the current-density, $A=J^a(\mathbf{q})$ and $B=J^b(-\mathbf{q})$,
we have that $\chi''_{AB}(\omega)=\Omega_\text{tot}\omega\sigma^\text{H}_{ab}(\omega,\mathbf{q})$, 
see Eq.~(\ref{eq_Kubo_exact}). Thus, Eq.~(\ref{eq_fluc}) is 
Eq.~(\ref{eq_j_fluc}) of the main text.

By direct analogy, and to make contact with a familiar quantity, we note that
the localization tensor for a finite system is recovered for the special case in which 
$A=\mu^a$ and $B=\mu^b$, where $\boldsymbol{\mu}=-e\mathbf{R}$ is the electric dipole operator and
\begin{equation}\label{eq_chi_r}
\frac{1}{\Omega_\text{tot}}\chi''_{\mu_a\mu_b}=\frac{1}{\omega}\sigma^\text{H}_{ab}.    
\end{equation}
By direct substitution of Eq.~(\ref{eq_chi_r}) into Eq.~(\ref{eq_fluc}) one recovers the following
well-known 
relationship for the localization tensor,~\cite{PhysRevLett.82.370,PhysRevB.62.1666,veithen2002}
\begin{equation}\label{eq_Lambda}
    \Lambda_{ab}= \frac{\hbar \Omega_\text{tot}}{\pi e^2}
    \int_0^\infty \frac{1}{\omega}\sigma^\text{H}_{ab}(\omega)\,d\omega,
\end{equation}
where $\Lambda_{ab}=\langle R^aR^b\rangle -\langle R^a\rangle \langle R^b\rangle $ is the 
second cumulant of the  total position (i.e., $N$ times the localization tensor of 
Souza, Wilkens and Martin, which is per electron~\cite{PhysRevB.62.1666}).

The parallel with the chirality index goes beyond the special molecular case. 
Consider the 
charge density $\rho(\mathbf{q})=-e\sum_j e^{-i\mathbf{q}\cdot\mathbf{r}_j}$, whose time derivative is related to
the current density through $\dot{\rho}(\mathbf{q})=-iq_aJ^a(\mathbf{q})$.
For $\omega>0$, this gives 
\begin{equation}
\chi''_{\rho\rho}(\omega)=\frac{q_aq_b}{\omega^2}
\chi''_{J^a J^b}(\omega).
\end{equation}
Finally, one finds
\begin{equation}\label{eq_rhorho}
\frac{1}{\Omega_\text{tot}}\langle \rho(\mathbf{q}); \rho(-\mathbf{q}) \rangle=
\frac{\hbar}{\pi}q_aq_b\int_0^\infty \frac{\sigma^\text{H}_{ab}(\omega,\mathbf{q})}{\omega}d\omega.
\end{equation}
For a finite system, $\rho(\mathbf{q})=-e(N-iq_aR^a)+\mathcal{O}(q^2)$ so 
the left-hand side of Eq.~(\ref{eq_rhorho}) is given by
$e^2q_aq_b\Lambda_{ab}/\Omega_\text{tot}+\mathcal{O}(q^3)$ and  Eq.~(\ref{eq_Lambda})
is recovered. 

The localization tensor is therefore the second-order-in-$\mathbf{q}$ 
contribution to the second cumulant of the charge density, and the chirality index is the
pseudoscalar part of the
first-order-in-$\mathbf{q}$ contribution to the second cumulant of the current density 
(see Eqs.~(\ref{eq_g_general})  and (\ref{eq_sum_rule}) of the main text).

We show in Table~\ref{tab_comparison} a comparison between the two quantities. 
The disconnected part of the second cumulant is nonzero in general for the localization tensor, 
$\langle R^a\rangle \langle  R^b \rangle\neq 0$ in the molecular limit, whereas for the
chirality index it vanishes identically, $\langle V^a\rangle \langle  \mathcal{L}^a \rangle= 0$, 
thus recovering Hansen's and Caldwell's expression, see Eq.~(\ref{eq_go_gL_gs}).
\begin{table*}[t]
	\caption{Schematic comparison between the localization tensor and the bulk chirality index of this work.}
	\label{tab_comparison}
	\begin{ruledtabular}
		\begin{tabular}{lcc}
			& Localization tensor  & Chirality index\\  
            \hline
			Second cumulant & $\langle \rho(\mathbf{q}) ; \rho(-\mathbf{q}) \rangle$ &
            $\langle J^a(\mathbf{q}) ; J^b(-\mathbf{q}) \rangle$\\ 
            Order in $\mathbf{q}$, symmetry & $\mathcal{O}(q^2)$, symmetric & 
            $\mathcal{O}(q)$, $\epsilon_{abc}$\\
            Molecular limit &$\langle R^a; R^b \rangle$ & $\Re \langle V^a ; \mathcal{L}^a \rangle$\\
            Disconnected part &$\langle R^a\rangle \langle  R^b \rangle\neq 0$ &
            $\langle V^a\rangle \langle  \mathcal{L}^a \rangle= 0$\\
            Sum rule &$\int_0^\infty \omega^{-1} \sigma^\text{H}_{ab}(\omega)d\omega$&
            $\frac{1}{2}\epsilon_{abc}\int_0^\infty \omega\Re\sigma_{abc}(\omega)d\omega$\\
		\end{tabular}
	\end{ruledtabular}
\end{table*}

%%%%%%%%%%%%%%%%%%%%%%%%%%

\section{$k=1$ sum rule in crystals}\label{app_sum}
This appendix is devoted to obtaining Eq.~(\ref{eq_k1_crystals}) of the main text by 
starting from Eq.~(\ref{eq_sigma_ab}).
For notational convenience, we define
$F^{ab}_\mathbf{k,q}=(H_\mathbf{k,q}^{A_a})^\dagger Q_\mathbf{k+q}H^{A_b}_\mathbf{k,q}$.
The $\mathbf{q}$-gradient of this operator reads as
\begin{equation}\label{eq_F}
\begin{split}
F^{ab}_{\mathbf{k},c}\equiv \frac{\partial F^{ab}_\mathbf{k,q}}{\partial q_c}\Big|_\mathbf{q=0}=&
\frac{e}{\hbar}(H^{A_a}_{\mathbf{k},c})^\dagger Q_\mathbf{k}(\partial_bH_\mathbf{k})\\
&-\frac{e^2}{\hbar^2}(\partial_aH_\mathbf{k})(\partial_c P_\mathbf{k})(\partial_bH_\mathbf{k})\\
&+\frac{e}{\hbar}(\partial_a H_\mathbf{k})Q_\mathbf{k}H_{\mathbf{k},c}^{A_b},
\end{split}
\end{equation}
where we have used $\partial_c Q_\mathbf{k}=-\partial_c P_\mathbf{k}$ on the second line and 
\begin{equation}
\begin{split}
H^{A_a}_{\mathbf{k},c}&=\frac{\partial H_\mathbf{k,q}^{A_a}}{\partial q_c}\Big|_\mathbf{q=0}\\
&=\frac{e}{2\hbar}\partial^2_{ac}H_\mathbf{k}-\frac{ig_s e\hbar}{4m_e}\,\epsilon_{acd}\,\sigma^d,
\end{split}
\end{equation}
where $\partial^2_{ac}\equiv \partial_{k_ak_c}$ represents the second derivative in momentum space.
It follows from Eq.~(\ref{eq_sigma_ab}) that 
\begin{equation}\label{eq_app_sigma_re}
\frac{i}{2}\,\epsilon_{abc}\int_0^\infty \omega \Re\sigma_{abc}(\omega)d\omega=
\frac{\pi}{2\hbar}\epsilon_{abc}\int_\mathbf{k}\Tr\left[ 
P_\mathbf{k}F^{ab}_{\mathbf{k},c}
\right],
\end{equation}
where we have used the convention given by Eq.~(\ref{eq_sigma_deriv}) to write
\begin{equation}
\epsilon_{abc}\frac{\partial \sigma^\text{H}_{ab}(\omega,\mathbf{q})}{\partial q_c}\Big|_\mathbf{q=0}=
i\epsilon_{abc}\Re\sigma_{abc}(\omega).
\end{equation}
In addition, we note that 
$(F_\mathbf{k,q}^{ab})^\dagger=F_\mathbf{k,q}^{ba}$, which implies the following two identities
\begin{equation}
\begin{split}
\Tr[P_\mathbf{k}F^{ab}_{\mathbf{k},c}]^*&=\Tr[P_\mathbf{k}F^{ba}_{\mathbf{k},c}],\\
\epsilon_{abc}\Tr\left[ P_\mathbf{k}F_{\mathbf{k},c}^{ab} \right]&=
i\epsilon_{abc}\Im\Tr\left[ P_\mathbf{k}F_{\mathbf{k},c}^{ab} \right].
\end{split}
\end{equation}
Upon substitution of the last identity into Eq.~(\ref{eq_app_sigma_re}), we find that
\begin{equation}\label{eq_app3}
\frac{1}{2}\epsilon_{abc}\int_0^\infty \omega
\Re\sigma_{abc}(\omega)d\omega = 
\frac{\pi}{2\hbar}\epsilon_{abc}\int_\mathbf{k}\Im\Tr\left[P_\mathbf{k}F^{ab}_{\mathbf{k},c}
\right].
\end{equation}
Since $\partial^2_{ac}H_\mathbf{k}$ is symmetric under $a\leftrightarrow c$ exchange, the orbital contribution to
the first line
of Eq.~(\ref{eq_F}) 
drops out from Eq.~(\ref{eq_app3})
upon contraction with the Levi-Civita symbol $\epsilon_{abc}$; a similar argument applies to the third 
line of Eq.~(\ref{eq_F}). This means that
\begin{equation}\label{eq_app4}
\begin{split}
\epsilon_{abc}\Tr[P_\mathbf{k}F_{\mathbf{k},c}^{ab}]=&
-\frac{ig_se^2}{2m_e}\Tr\left[
P_\mathbf{k}\sigma^aQ_\mathbf{k}(\partial_aH_\mathbf{k})
\right]\\
&-\frac{e^2}{\hbar^2}\epsilon_{abc}\Tr\left[
P_\mathbf{k}(\partial_aH_\mathbf{k})(\partial_cP_\mathbf{k})(\partial_bH_\mathbf{k})
\right]\\
&-\frac{ig_se^2}{2m_e}\Tr[P_\mathbf{k}(\partial_aH_\mathbf{k})Q_\mathbf{k}\sigma^a],
\end{split}
\end{equation}
where we have used the following Levi-Civita identities: $\epsilon_{abc}\epsilon_{acd}=-2\delta_{bd}$ and 
$\epsilon_{abc}\epsilon_{bcd}=2\delta_{ad}$. Since we are interested in taking the $\Im$ part of 
Eq.~(\ref{eq_app4}), to simplify the two contributions that involve the Pauli matrices, we note
that $\Im\Tr[(-i)P_\mathbf{k}O_\mathbf{k}]=-\Re\Tr[P_\mathbf{k}O_\mathbf{k}]$, for an arbitrary operator $O_\mathbf{k}$. Additionally, $\Re\Tr[P_\mathbf{k}O_\mathbf{k}]=\Re\Tr[P_\mathbf{k}O^\dagger_\mathbf{k}]$. This means that
\begin{equation}
\begin{aligned}
\frac{g_s e^2}{2m_e}&
\int_{\mathbf{k}}\Im\Tr\Big[
-iP_{\mathbf{k}}\sigma^a Q_{\mathbf{k}}
(\partial_a H_{\mathbf{k}})-iP_{\mathbf{k}}(\partial_a H_{\mathbf{k}})
Q_{\mathbf{k}}\sigma^a
\Big]
\\
&\qquad =-\int_{\mathbf{k}}\frac{g_s e^2}{m_e}
\Re\Tr\left[
P_{\mathbf{k}}(\partial_a H_{\mathbf{k}})
Q_{\mathbf{k}}\sigma^a
\right]
\\
&\qquad =-2e^2\tilde{g}_\sigma.
\end{aligned}
\end{equation}
For the orbital part, which is given by the second line on the right-hand side of Eq.~(\ref{eq_app4}),
we use the idempotency of $P_\mathbf{k}$, i.e., $P^2_\mathbf{k}=P_\mathbf{k}$, in order to write 
$\partial_cP_\mathbf{k}=P_\mathbf{k}(\partial_cP_\mathbf{k})Q_\mathbf{k}
+Q_\mathbf{k}(\partial_cP_\mathbf{k})P_\mathbf{k}$. It follows that
\begin{equation}
\begin{split}
-\frac{e^2}{\hbar^2}&\epsilon_{abc}\Im\Tr\left[
P_\mathbf{k}(\partial_aH_\mathbf{k})(\partial_cP_\mathbf{k})(\partial_bH_\mathbf{k})\right]\\
&=-\frac{e^2}{\hbar^2}\epsilon_{abc}\Im\Tr\left[
P_\mathbf{k}(\partial_aH_\mathbf{k})P_\mathbf{k}(\partial_cP_\mathbf{k})Q_\mathbf{k}(\partial_bH_\mathbf{k})\right]\\
&\quad-\frac{e^2}{\hbar^2}\epsilon_{abc}\Im\Tr\left[
P_\mathbf{k}(\partial_aH_\mathbf{k})Q_\mathbf{k}(\partial_cP_\mathbf{k})P_\mathbf{k}(\partial_bH_\mathbf{k})\right]\\
&=-\frac{2e^2}{\hbar^2}\epsilon_{abc}\Im\Tr\left[
P_\mathbf{k}(\partial_aH_\mathbf{k})Q_\mathbf{k}(\partial_cP_\mathbf{k})P_\mathbf{k}(\partial_bH_\mathbf{k})\right].
\end{split}
\end{equation}
We have used the fact that 
$P_\mathbf{k}(\partial_aH_\mathbf{k})P_\mathbf{k}(\partial_cP_\mathbf{k})Q_\mathbf{k}(\partial_bH_\mathbf{k})$ and 
$P_\mathbf{k}(\partial_aH_\mathbf{k})Q_\mathbf{k}(\partial_cP_\mathbf{k})P_\mathbf{k}(\partial_bH_\mathbf{k})$ are complex conjugates of each other with $a\leftrightarrow b$ exchanged, meaning that they contribute equally under $\epsilon_{abc}\Im$.
We now exploit the fact that $-\Im\Tr[O]=\Im\Tr[O^\dagger]$, for any operator $O$, in order to write
\begin{equation}
\begin{split}
-\frac{2e^2}{\hbar^2}&\epsilon_{abc}\int_\mathbf{k}\Im\Tr\left[
P_\mathbf{k}(\partial_aH_\mathbf{k})Q_\mathbf{k}(\partial_cP_\mathbf{k})P_\mathbf{k}(\partial_bH_\mathbf{k})\right]\\
&=\frac{2e^2}{\hbar^2}\epsilon_{abc}\int_\mathbf{k}\Im\Tr\left[
(\partial_bH_\mathbf{k})P_\mathbf{k}(\partial_cP_\mathbf{k})Q_\mathbf{k}(\partial_aH_\mathbf{k})P_\mathbf{k}\right]\\
&=\frac{2e^2}{\hbar^2}\epsilon_{abc}\int_\mathbf{k}\Im\Tr\left[
P_\mathbf{k}(\partial_cP_\mathbf{k})Q_\mathbf{k}(\partial_aH_\mathbf{k})P_\mathbf{k}(\partial_bH_\mathbf{k})\right]\\
&=\frac{2e^2}{\hbar^2}\epsilon_{abc}\int_\mathbf{k}\Im\Tr\left[
P_\mathbf{k}(\partial_aP_\mathbf{k})Q_\mathbf{k}(\partial_bH_\mathbf{k})P_\mathbf{k}(\partial_cH_\mathbf{k})\right]\\
&=-2e^2\tilde{g}_L.
\end{split}
\end{equation}
On the second line we have used the cyclic property of the trace, while on the third line we have 
relabeled the dummy indices $(a,b,c)\to(b,c,a)$ and we have used the fact that $\epsilon_{bca}=\epsilon_{abc}$.

By gathering everything together,
\begin{equation}
\frac{1}{2}\epsilon_{abc}\int_\mathbf{k}\Im \Tr[P_\mathbf{k}F_{\mathbf{k},c}^{ab}]=
-e^2(\tilde{g}_L+\tilde{g}_\sigma)=-e^2\tilde{g}_0.
\end{equation}
Finally, upon substitution of the latter expression into Eq.~(\ref{eq_app3}), we obtain 
\begin{equation}
\frac{1}{2}\epsilon_{abc}\int_0^\infty\omega\Re\sigma_{abc}(\omega)d\omega=
-\frac{\pi e^2}{\hbar}\tilde{g}_0,
\end{equation}
which is Eq.~(\ref{eq_k1_crystals}) of the main text, as we wanted to demonstrate.

%%%%%%%%%%%%%%%%%%%%%%%%%%%%%%%%
%%%%%%%%%%%%%%%%%%%%%%%%%%%%%%%%

\section{Computational details}\label{app_comp}
All our calculations are performed with a custom version of the
\textsc{abinit} package~\cite{Verstraete2025} (v10.9.3)
with pseudopotentials from the \textsc{pseudodojo}
website (v0.4.1)~\cite{vanSetten2018}.
\subsection{Molecules}
For both molecules considered in this work,  H$_2$O$_2$ and the hypothetical CHX$_1$X$_2$X$_3$ molecule,
we use scalar relativistic pseudopotentials
under the local density approximation (LDA) for the exchange and correlation functional, 
and we employ a plane-wave energy
cutoff of 40 Ha and a single $\mathbf{k}$ point at $\Gamma$.

To simulate the isolated H$_2$O$_2$ molecule, we consider a
cubic cell of $12\times12\times12$~\AA$^3$.
For our calculations, all structures share the distances
$d(\mathrm{O{-}O})=1.452\,\text{\AA}$ and
$d(\mathrm{O{-}H})=0.965\,\text{\AA}$, and the angle
$\angle(\mathrm{O{-}O{-}H}) = \ang{100.0}$, while the
dihedral H--O--O--H angle is varied without any structural relaxation.

For the CHX$_1$X$_2$X$_3$ molecule, we consider a hexagonal simulation cell
with all edges 20.0~\AA\, long. The hexagonal cell is not required and is intended to reduce numerical noise,
since it respects the threefold symmetry of the atomic positions. We show in 
Table~\ref{tab_mol} the position of each atom in Cartesian coordinates. 
\begin{table}[t]
	\caption{Cartesian coordinates (in \AA) of each atom of the hypothetical 
    CHX$_1$X$_2$X$_3$ molecule.}
	\label{tab_mol}
	\begin{ruledtabular}
		\begin{tabular}{lrrr}
			& $x$ & $y$ & $z$ \\  
            \midrule
			C &0.00000 &0.00000  & 10.00000   \\
			 H & 0.00000 &0.00000   & 11.09000\\
         X$_1$ &1.66877&0.00000&9.41000\\
         X$_2$ &$-0.83439$&1.44520&9.41000\\
         X$_3$ &$-0.83439$&$-1.44520$&9.41000\\
		\end{tabular}
	\end{ruledtabular}
\end{table}

\subsection{The NaCl$_\lambda$Br$_{1-\lambda}$O$_3$ crystal}
We use scalar relativistic pseudopotentials under the PBEsol parametrization of the 
generalized gradient approximation for the exchange and correlation functional.
We employ a plane-wave energy
cutoff of 40 Ha and we sample the Brillouin zone with $4\times 4\times 4$ $\mathbf{k}$-points.
For our calculations along the chemical path controlled by the $\lambda$ parameter, we keep the structure
fixed to that of the experimental structure of NaClO$_3$, as reported in Ref.~\cite{Abrahams:a15196}.
For completeness, we show in Table~\ref{tab_naclo3} the symmetrically inequivalent positions of the atoms.
\begin{table}[t]
\centering
\caption{Experimental crystal structure of NaClO$_3$ with space 
group $P2_13$, from Ref.~\cite{Abrahams:a15196}.
The conventional cubic cell is constructed from the following lattice vectors, 
$\mathbf{a}_1 = a\,\hat{\mathbf{x}}$, $\mathbf{a}_2 = a\,\hat{\mathbf{y}}$,
$\mathbf{a}_3 = a\,\hat{\mathbf{z}}$, where $a = 6.57584$~\AA.
Reduced coordinates are given for 
the symmetry-inequivalent positions only.}
\label{tab_naclo3}
\begin{ruledtabular}
\begin{tabular}{lcccc}
Atom & Wyckoff & $x$ & $y$ & $z$ \\
\midrule
Na & $4a$  & 0.06869 & 0.06869    & 0.06869    \\
Cl & $4a$  & 0.41822  & 0.41822    & 0.41822    \\
O  & $12b$ & 0.30347  & 0.59239 & 0.50468 \\
\end{tabular}
\end{ruledtabular}
\end{table}

\subsection{Trigonal selenium}
For our calculations on trigonal selenium, we use fully relativistic LDA pseudopotentials
and employ a plane-wave energy
cutoff of 40 Ha. The Brillouin zone is sampled with $16\times 16\times 12$ $\mathbf{k}$-points. 
We consider both enantiomorphs with
space groups $P 3_121$ and $P 3_221$, one being the mirror image of the other. We 
employ a hexagonal primitive cell with lattice vectors
$a=b=4.3662\,\text{\AA}$ and $c=4.9536\,\text{\AA}$, which contains three Se atoms 
on the Wyckoff
$3a$ site, with reduced coordinates $(x, 0, \frac{1}{3})$ in the $P3_121$ structure, with 
$x=0.2254$~\cite{10.1021/ic50054a037}. The $P3_221$ structure
is obtained
by applying the mirror $z \to -z$.
%

%\bibliographystyle{apsrev4-2}
%\bibliography{biblio}


\end{document}